\RequirePackage[T1]{fontenc}
\documentclass[10pt,journal]{IEEEtran}
\newcommand{\narrowonly}[1]{#1}
\newcommand{\wideonly}[1]{}
\usepackage{amsmath,amssymb,mathtools,booktabs}
\usepackage{tikz}
\usetikzlibrary{arrows.meta}
\usepackage[hidelinks]{hyperref}
\hypersetup{pdftitle={A Two-Way Transport Bound for Recovering Pairs and the AND-OR Interference Channel},
pdfauthor={Zhiheng Sha}}
\newtheorem{theorem}{Theorem}[section]
\newtheorem{lemma}[theorem]{Lemma}
\newtheorem{proposition}[theorem]{Proposition}
\newtheorem{corollary}[theorem]{Corollary}

\newcommand{\A}{\mathcal A}
\newcommand{\B}{\mathcal B}
\newcommand{\X}{\mathcal X}
\newcommand{\E}{\mathbb E}
\newcommand{\Prb}{\mathbb P}
\newcommand{\ind}{\mathrm{1}}
\newcommand{\given}{\,\vert\,}
\newcommand{\unm}{\mathop{\textstyle\int}\nolimits_{\!*}}
\newcommand{\Mark}{\mathrm M}
\newcommand{\midset}{\mathcal D}
\newcommand{\normc}{\mathcal N}
\newcommand{\Env}{\mathcal E}
\newcommand{\Cov}{\operatorname{Cov}}
\newcommand{\Var}{\operatorname{Var}}
\newcommand{\atanh}{\operatorname{atanh}}
\newcommand{\code}[1]{\nolinkurl{#1}}
\newcommand{\floor}[1]{\lfloor #1\rfloor}
\newcommand{\ceil}[1]{\lceil #1\rceil}

\allowdisplaybreaks[2]
\title{A Two-Way Transport Bound for Recovering Pairs and the AND--OR Interference Channel}
\author{Zhiheng Sha\thanks{The author is with Northeast Normal University, Changchun 130024, China (e-mail: \mbox{zhihengsha@nenu.edu.cn}).}}
\begin{document}
\maketitle
\begin{abstract}
Two senders transmit binary words without feedback. One receiver
sees their bitwise conjunction and the other their bitwise disjunction.
Each must recover its own message for every message pair.
We bound the zero-error sum capacity of this interference channel
by $1.0632538945493$ bits per use. For recovering pairs on
$n>0$ points, the product of the family sizes is strictly less
than $(2.08964)^n$, improving the bound $(2.11946)^n$.
Call the support of the first input a row and the complement of
the second support a column. Our two-way transport inequality holds for any
two row laws and any two column laws on the same cancellative
pair. Optimal bit couplings may be incompatible with the word
laws. We couple two rows as templates to minimize the expected
weight of positions missed by both. The rows determine the order in
which we couple the columns. This coupling bounds projection
entropies and gives a feasible gain in the column optimization.
Local prices make the two optima cancel when we reverse
the roles and add the bounds. This can strictly improve the
coordinatewise entropy bound obtained with independent templates.
We apply the inequality to posterior laws obtained by randomly
marking row-column intersections under a weighted law.
A separate coupling of the outputs uses exact decoding after we exchange inputs between transmissions.
A finite certificate with explicit interpolation errors bounds
the cost at every coordinate.
\end{abstract}
\section{Introduction}\label{intro}
Two senders share a binary interference channel. At each use
one receiver observes the AND of the inputs and the other their
OR.\footnote{Levi et al.~\cite[arXiv v2, Sec.~III-A]{LVLE} put the OR receiver
first. We follow Nair and Yazdanpanah \cite[Sec.~II]{NY} and put
the AND receiver first.}
Each sender encodes its own message into an $n$-bit word without
feedback. Each receiver must identify its own message from its
output alone, for every pair of messages. Giving the senders disjoint coordinates achieves a sum rate
of one bit per use.
Can simultaneous use of the same coordinates improve this rate?

With vanishing average error, Nair and Yazdanpanah
\cite[Prop.~1]{NY} achieved a sum rate above $1.015$ bits per use. For zero error, a sum rate above one
would disprove the Boolean sandglass conjecture of Simonyi
\cite[pp.~389--390]{AS}. We first state the bound as a finite
inequality for sets.

\subsection{Recovering pairs and the channel}
Let $[n]=\{1,\ldots,n\}$. Two families $\A,\B\subseteq 2^{[n]}$
form a \emph{recovering pair} if for all $A,A'\in\A$ and $B,B'\in\B$,
\begin{equation}\label{original}
\begin{aligned}
 A\cup B=A'\cup B'&\ \Longrightarrow\ A=A',\\
 A\cap B=A'\cap B'&\ \Longrightarrow\ B=B'.
\end{aligned}
\end{equation}
The conjectured bound is $|\A||\B|\le 2^n$. Equality holds if
$\A$ consists of all supersets of a fixed set $S$ and $\B$ of all
subsets of $S$. Then the union is $A$ and the intersection is $B$.

\begin{theorem}\label{main}
For every integer $n\ge0$ and every recovering pair on $[n]$,
\begin{equation}\label{result}
 |\A||\B|\le 2^{\beta_* n},\qquad
 \beta_*=\frac{10632538945493}{10^{13}}.
\end{equation}
For $n>0$, $2^{\beta_* n}<(2.08964)^n$.
\end{theorem}

Transmit the indicators of $A^c$ and $B^c$, where complements
are in $[n]$. The output supports are $(A\cup B)^c$ and
$(A\cap B)^c$. Thus \eqref{original} supplies both decoders.
Conversely, each encoder of a zero-error code with nonempty message
sets is injective, as one sees by fixing the other message.
Complementing both codebooks gives \eqref{original} with the same
message counts. Write $C_{\mathrm{sum},0}$ for the supremum of
$n^{-1}\log(|\A||\B|)$ over such codes of all positive lengths.
All logarithms are binary except for $\ln$.

\begin{corollary}\label{capacity}
The zero-error sum capacity in bits per use satisfies
\[
 1\le C_{\mathrm{sum},0}\le\beta_*=1.0632538945493.
\]
\end{corollary}
\begin{IEEEproof}
Divide the logarithm of \eqref{result} by $n$. Taking the supremum
over all codes gives the upper bound. The fixed-set example
achieves the lower bound.
\end{IEEEproof}
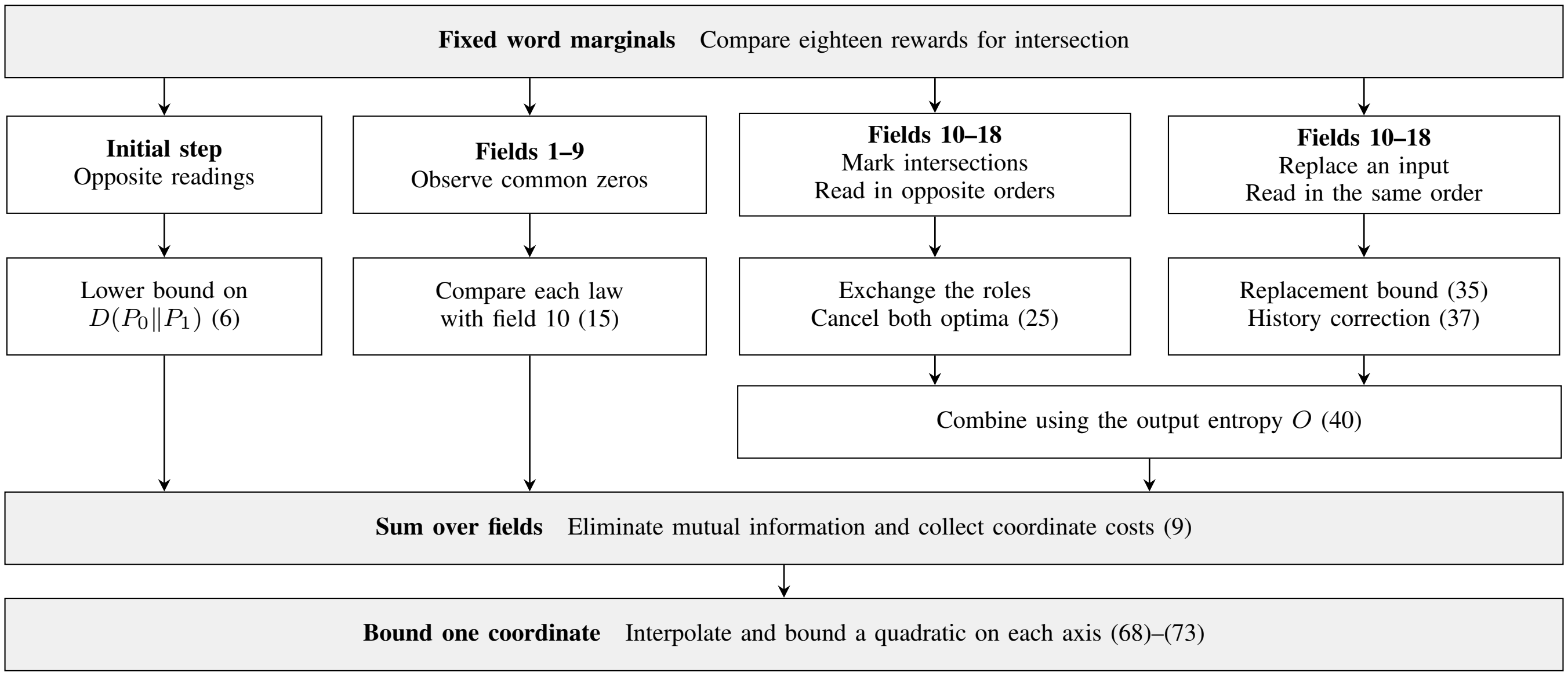
\begin{figure*}[!t]
\centering
\begin{tikzpicture}[x=.01\textwidth,y=1em,
 box/.style={draw,align=center,inner xsep=1pt,inner ysep=4pt,
   font=\footnotesize,minimum height=3.15em},
 link/.style={-{Stealth[length=4pt,width=4pt]},line width=.5pt},
 band/.style={box,minimum width=.98\textwidth,minimum height=2.35em,
   fill=black!6}]
\node[band] (root) at (50,0)
  {\textbf{Fixed word marginals}\quad Compare eighteen rewards for intersection};
\node[box,minimum width=.198\textwidth] (init) at (11,-4)
  {\textbf{Initial step}\\Opposite readings};
\node[box,minimum width=.222\textwidth] (early) at (34,-4)
  {\textbf{Fields 1--9}\\Observe common zeros};
\node[box,minimum width=.246\textwidth] (tr) at (59.5,-4)
  {\textbf{Fields 10--18}\\Mark intersections\\Read in opposite orders};
\node[box,minimum width=.246\textwidth] (re) at (86.5,-4)
  {\textbf{Fields 10--18}\\Replace an input\\Read in the same order};
\node[box,minimum width=.198\textwidth] (a) at (11,-8.6)
  {Lower bound on\\$D(P_0\Vert P_1)$ \eqref{start}};
\node[box,minimum width=.222\textwidth] (b) at (34,-8.6)
  {Compare each law\\with field 10 \eqref{earlyformula}};
\node[box,minimum width=.246\textwidth] (c) at (59.5,-8.6)
  {Exchange the roles\\Cancel both optima \eqref{transportineq}};
\node[box,minimum width=.246\textwidth] (d) at (86.5,-8.6)
  {Replacement bound \eqref{rep}\\History correction \eqref{correction}};
\node[box,minimum width=.518\textwidth,minimum height=2.35em] (join)
  at (73,-12.35) {Combine using the output entropy $O$ \eqref{lateformula}};
\node[band] (sum) at (50,-15.8)
  {\textbf{Sum over fields}\quad Eliminate mutual information and collect coordinate costs \eqref{master}};
\node[band] (end) at (50,-19.25)
  {\textbf{Bound one coordinate}\quad Interpolate and bound a quadratic on each axis \eqref{sumprice}--\eqref{axis}};
\foreach \s/\t in {init/a,early/b,tr/c,re/d}{
  \draw[link] (root.south -| \s.north) -- (\s.north);
  \draw[link] (\s.south) -- (\t.north);
}
\foreach \s in {c,d}{\draw[link] (\s.south) -- (join.north -| \s.south);}
\foreach \s in {a,b,join}{\draw[link] (\s.south) -- (sum.north -| \s.south);}
\draw[link] (sum.south) -- (end.north);
\end{tikzpicture}
\caption{Proof of Theorem~\ref{main}. Field 10 is the reference for the first nine fields and
starts the last nine. The two branches on the right use separate experiments
with the same output marginals. Transport starts with optimal rows in one
direction and optimal columns in the other.}
\label{flow}
\end{figure*}

Nair and Yazdanpanah \cite[Prop.~2]{NY} bounded the sum rate
by $1.18031$ bits per use for vanishing average error. Their
construction \cite[Sec.~II-A]{NY} gives a rate below $\beta_*$.
These bounds leave open whether the two sum capacities differ.
For recovering pairs, Mond, Souza, and Versteegen \mbox{\cite[Th.~1.2]{MSV}} proved the
product bound $(2.2543)^n$. Costa \cite[Th.~1.1]{Costa}
combined two entropy estimates to obtain $(2.23949)^n$. Demin proved $(2.13)^n$
\cite[Th.~1]{D1} and then $(2.11946)^n$
\cite[Cor.~9]{D2}. Relative to the latter bound, the gap between
the sum-rate upper bound and one bit decreases by about $24.4\%$.

\subsection{Why two transport problems arise}
Write $X=A^c$ and $Y=B$, and call them a row and a column.
The first receiver sees $X\setminus Y$. Complementing the second
output gives $Y\setminus X$, which identifies $Y$ and reveals
the row on $Y$. For \emph{any} legal column $C$, knowing the row outside
$C$ suffices to recover it. Hence only positions missed by both
$Y$ and $C$ can cost additional entropy. We can choose how to
couple the two columns to reduce these common misses.

Optimizing each coordinate separately may require an impossible
joint law. For example, suppose both words are uniform on
$\{000,011,101,110\}$. Each pair of corresponding bits can avoid
$00$ by taking opposite values. Doing this everywhere would make the words complements.
Complementing three bits reverses parity, yet both words have even parity. Such an
obstruction also arises for the conditional laws used below.

We weight each pair by $f^{|X\cap Y|}$ and scale the rows
and columns to restore uniform marginals. Mark each point of
$X\cap Y$ independently with probability $\tau=1-1/f$.
The identity $f(1-\tau)=1$ makes the two words independent
given the mark. Repeat the entire experiment independently.
Fix the two marks, which specify two posterior row laws and two
posterior column laws. Let $G_X$ and
$G_Y$ be the largest reductions in weighted common misses that
couplings of the two rows and of the two columns can achieve over
independent sampling.

Start with an optimal coupling of the rows. The rows specify an
order in which to couple the columns. We use these columns twice,
to bound the entropy of row projections and to compare the gain of
this particular coupling with $G_Y$. The price of a common row miss
covers two column entropies, with a credit for reducing column
misses. A pair of local equations sets both prices. In the row estimate we
can credit $G_X$ and charge at most $G_Y$. Starting afresh with
optimal columns reverses the two roles. Adding cancels the
optima, and any shortfall in a constructed coupling's gain
reduces the combined cost.

\subsection{Relation to earlier methods}
In their proof of the $(9/4)^n$ bound for cancellative pairs,
Fang and Huang \cite[Th.~1.1 and pp.~4, 7]{FH} scale a matrix to
uniform marginals and reveal a random superset of the union.
They also describe intersection sampling and allow a variable
weight. We compare several weights on the same codebooks and
combine the estimates by tracking divergences between successive
laws.

Demin's opposite orders of exposure \cite[Lemma~2]{D1}, \cite[Lemma~2]{D2}
preserve independence across a cut. In \cite[eqs.~(5), (11), (12)]{D1}
he compares a feasible coupling with the maximum weighted
overlap of a row and a column. An optimizer for that same
overlap supplies the two words that set the reading order.
In \cite[Prop.~6, eq.~(17)]{D2} he chooses a template maximizing
a function that also appears at a random successor. Bounding the
expectation by that maximum cancels the two terms.
He also minimizes two mutual informations separately over
cross-family couplings \cite[Th.~10]{D2}.

Here each optimization couples two laws of the \emph{same} family.
The same feasible coupling serves both the projection tests and
the comparison with the reverse optimum. The local prices link the
two optimizations so that their values cancel at fixed marks.
Theorem~\ref{sim} allows any two row laws and any two column
laws on the same cancellative pair. It needs only decoding with
the other input fixed. To relate the residual entropies to the
outputs in \eqref{balance} and to decode after replacing an input, we use full recovery.
In Section~\ref{replace} a separate coupling reads the two outputs
in the same order, preserving each output's predictions even
when we observe both pasts.

For Theorem~\ref{main} we vary the reward for each intersection
point over eighteen values, called fields. We use transport at nine. At the other nine we observe
common zeros in two steps. Fig.~\ref{flow} shows how the estimates
combine.

In the four-coordinate example of Section~\ref{gainexample},
two-way transport strictly improves on independent templates
even with both projection tests. At the lower left corner
of the E rectangle in Section~\ref{examples}, switching just the
field-ten posterior estimate to independent templates raises
the normalized single-site bound above $1.06359>\beta_*$. We keep all history
planes and the other fields fixed.

\section{Decoding and notation}\label{pre}
Let $\X=\{A^c:A\in\A\}$. We identify sets with their binary words.
Use $X,Y$ for random words in $\X,\B$ and $\mathbf{x},\mathbf{y}$
for fixed words. Put
\[
 Z=X\setminus Y,\qquad W=Y\setminus X,\qquad K=X\cap Y .
\]
The transmitted supports are $X,Y^c$ and the output supports
are $Z,W^c$. Since $Z=(A\cup B)^c$ and $W=A\cap B$ for
$X=A^c$, $Y=B$, condition \eqref{original} is equivalent to
\begin{equation}\label{dec}
\begin{aligned}
 \mathbf{x}\setminus\mathbf{y}=\mathbf{x}'\setminus\mathbf{y}'
    &\ \Longrightarrow\ \mathbf{x}=\mathbf{x}',\\
 \mathbf{y}\setminus\mathbf{x}=\mathbf{y}'\setminus\mathbf{x}'
    &\ \Longrightarrow\ \mathbf{y}=\mathbf{y}'
\end{aligned}
\end{equation}
for all $\mathbf{x},\mathbf{x}'\in\X$ and $\mathbf{y},\mathbf{y}'\in\B$.
Holding the other input fixed in each implication gives the weaker
cancellative condition. For example, if both families of difference
inputs consist of all singletons on three points, the other singleton
resolves an empty difference. Without it, all diagonal pairs look
alike. In the replacement argument we must decode without knowing
which replacement was used.

For $D\subseteq[n]$ write $X_D$ for the projection with its positions.
By \eqref{dec}, $Z$ determines $X$ and then $K=X\setminus Z$.
Thus $Z$ and $(X,K)$ determine each other, as do $W$ and $(Y,K)$.
For every fixed $C\in\B$, $X_{C^c}$ determines $X$ because it
specifies $X\setminus C$. The corresponding assertions hold for
columns.

If a family is empty the product is zero, and for $n=0$ there
is only one subset. Henceforth both families are nonempty and $n>0$.
Let $\mu_X,\mu_Y$ be the uniform word laws and put
\[
 P_0=\mu_X\otimes\mu_Y,\qquad R=\log(|\A||\B|).
\]
Every coupling of these laws has the same sum of marginal entropies
$H(X)+H(Y)=R$ in bits per block. Recovery holds on the entire
Cartesian product, so we may use dependent couplings in a converse.
For the current coupling write
\[
 I=I(X;Y),\qquad J=\E|K|,\qquad O=\tfrac12[H(Z)+H(W)] .
\]
A subscript $i$ denotes a coordinate and $k$ a field. At a fixed
coordinate write $x=\Prb(X_i=1)$, $y=\Prb(Y_i=1)$ and
$j=\Prb(i\in K)$. Only $j$ can vary with the field.
Every field satisfies the Fr\'echet bounds
$\max(0,x+y-1)\le j\le\min(x,y)$. The output differences have
means $x-j$ and $y-j$.

We use standard finite-alphabet entropy and divergence, with
$0\log 0=0$. Conditional laws on null branches are immaterial.
Write $h$ for binary entropy, $d$ for binary divergence and
\mbox{$z_+=\max(z,0)$}. The perspective $m h(z/m)$ on $0\le z\le m$
is concave by Jensen's inequality with weights proportional to
$m$ and is zero at $m=0$. We call the Bernoulli cross-entropy
at $q=1/(1+2^s)$ the expected ideal code length. For real $s$
it bounds $h(p)$ by an affine function of $p$,
\begin{equation}\label{code}
 h(p)+d(p\Vert q)=\ell(s)+sp,\qquad \ell(s)=\log(1+2^{-s}).
\end{equation}
In particular, $\ell(s)=\max_{0\le p\le1}\{h(p)-sp\}$.

\section{Comparing eighteen fields}\label{fields}
\subsection{An intersection reward}
Both differences vanish on $K$, yet either one determines $K$.
To exploit this constraint we increase the expected overlap while
keeping each word uniform.
For $f>1$ we reward each site of $K$ by $g=\log f$ bits.
We call $g$ the \emph{field} and $f$ its factor.

\begin{lemma}\label{gibbs}
Among couplings $P$ of $\mu_X,\mu_Y$, the functional
$g\E_P|K|-D(P\Vert P_0)$ has a unique maximizer $P^{(f)}$.
There are strictly positive functions $r_f,s_f$ such that
\[
 P^{(f)}(\mathbf{x},\mathbf{y})=
 r_f(\mathbf{x})s_f(\mathbf{y}) f^{|\mathbf{x}\cap\mathbf{y}|}.
\]
Put $P_k=P^{(f_k)}$, $g_k=\log f_k$, $I_k=D(P_k\Vert P_0)$
and $J_k=\E_k|K|$, where $\E_k$ denotes expectation under $P_k$.
For every coupling $P$ of the same marginals,
\begin{equation}\label{div}
 D(P\Vert P_k)=D(P\Vert P_0)-I_k-g_k(\E_P|K|-J_k).
\end{equation}
\end{lemma}
\begin{IEEEproof}
The feasible set is compact and convex. Since
$D(P\Vert P_0)=R-H_P(X,Y)$, strict concavity gives uniqueness.
If an optimal table had a zero entry, mixing in a fraction
$\epsilon$ of $P_0$ would add a positive multiple of
$\epsilon\log(1/\epsilon)$ to the entropy from the zero entries,
up to $O(\epsilon)$. All other terms change by $O(\epsilon)$,
which contradicts optimality.

Perturb two opposite corners of any rectangle by $+\epsilon$
and the other two by $-\epsilon$. The derivative vanishes, so
$\log(P^{(f)}/P_0)-g|K|$ has zero alternating sum on each
rectangle. Fixing a reference row and column expresses it as
a sum of a row function and a column function, also for a single
row or column. This proves the factorization. The row and column
terms have the same expectations under $P$ and $P_k$.
Subtract the expectations of $\log(P_k/P_0)$ to obtain \eqref{div}.
Conversely, this calculation applies to any scaled law with
these marginals. By nonnegativity of divergence it maximizes
the functional.
\end{IEEEproof}

Fang and Huang \cite[pp.~4, 7]{FH} use $3^{-|X\cup Y|}$ and
also consider $\lambda_{\rm FH}^{|X\cup Y|}$ for
$0<\lambda_{\rm FH}<1$. Absorbing the factors for $|X|$ and
$|Y|$ into the marginal scalings gives $f=1/\lambda_{\rm FH}$.
Every such law gives a bound on the same $R$ because decoding
works for every input pair.

\subsection{What the field estimates must provide}
We seek a lower bound on the first divergence and one
inequality for each field, of the forms
\begin{align}
 D(P_0\Vert P_1)&\ge\gamma\Big(R-\sum_i T_i\Big),
       \quad\gamma=0.03769,\label{start}\\
 A_k R&\le d_k I_k+e_k D(P_k\Vert P_{10})+\sum_i C_{ki}.
 \label{step}
\end{align}
Here $T_i,C_{ki}$ are coordinate costs. Each inequality concerns
the sum over all coordinates. The terms involving $I_k$ measure
the entropy lost in reweighting. Comparing neighboring fields by
\eqref{div} will turn them into overlap terms.

At factors below four, we observe the common zeros twice
(Section~\ref{early}). A reference experiment at factor four
makes the inputs independent given both observations. Comparing
with that experiment costs the divergence in \eqref{step}.
At and above four, we use two independent copies of an
intersection mark and no such comparison. The two methods thus
share field ten as the reference for the first and the starting
point for the second.

\begin{table*}[!t]
\centering
\setlength{\tabcolsep}{4pt}
\renewcommand{\arraystretch}{1.18}
\begin{minipage}[t]{.477\textwidth}
\centering
\caption{Early fields and projection weights}
\label{earlyparams}
\footnotesize
\begin{tabular}{@{}rrrrrr@{}}
\toprule
$k$&$f_k$&$r_k$&$\eta_k$&$e_k^0$&$m_k$\\
\midrule
1&2.75&.36040&.024&.08128&975628864\\
2&2.8204&.34058&.024&.07574&992568842\\
3&2.8974&.31686&.022&.07582&993954445\\
4&2.9852&.29256&.020&.08563&995916290\\
5&3.1045&.25604&0&.09315&1000986857\\
6&3.2626&.20968&0&.08837&1003642793\\
7&3.4455&.15827&0&.07493&1006678814\\
8&3.6273&.10034&0&.07523&1008213497\\
9&3.817&.05120&0&.06604&1015009930\\
\bottomrule
\end{tabular}
\end{minipage}\hfill
\begin{minipage}[t]{.513\textwidth}
\centering
\caption{Late fields and entropy weights}
\label{lateparams}
\footnotesize
\begin{tabular}{@{}rrrrrr@{}}
\toprule
$k$&$f_k$&$10^9w_k$&$10^9\theta_k$&$10^9p_k$&$10^9\nu_k$\\
\midrule
10&4&92752010&18036249&34474831&41858143\\
11&4.1835&80618679&16361085&33838924&38034450\\
12&4.5&56119582&9545048&12530814&17745189\\
13&4.668&62242890&10897716&16036549&19946296\\
14&5&24222399&4717441&8687016&7456284\\
15&5.173&30174918&5325867&8688525&8426059\\
16&5.5&21626020&3422447&4716771&4819193\\
17&5.79&28099554&4917530&8367658&6179078\\
18&6.5&51548491&8754053&16023398&495652\\
\bottomrule
\end{tabular}
\end{minipage}
\end{table*}

Tables~\ref{earlyparams} and~\ref{lateparams} specify one choice
of nine fields for each method. All finite decimals in the tables
are exact. For $k\le9$, let
\[
 e_k=e_k^0m_k/10^9,\qquad A_k=d_k=e_k r_k .
\]
Here $r_k$ is the second retention probability, and $\eta_k$ is
a multiplier for a projection inequality. For example,
$e_1=0.07929911406592$. For $k\ge10$ set $e_k=0$ and, omitting
the field index on the right, put
\begin{equation}\label{weights}
\begin{aligned}
 t&=\theta/w,\qquad \lambda=p/w,\qquad o_k=w+2p+\nu/2,\\
 A_k&=w+2p-\theta/2+3\nu/4,\\
 d_k&=w+2p-\theta+\nu .
\end{aligned}
\end{equation}
We have $0<t<1$ and $1/5\le\lambda\le1/2$. These ratios
set the prices in Section~\ref{transport}. The coefficient $o_k$
weights the mean output entropy $O$ in Section~\ref{savings}.

\subsection{Eliminating the mutual informations}
\begin{proposition}\label{combine}
Let $D_k=\sum_{l=k}^{18}d_l$, $E_k=\sum_{l=1}^k e_l$
and $E_0=0$. Put $\Gamma_k=D_k-E_{k-1}$ through field ten
and $\Gamma_k=D_k$ thereafter, with $\Gamma_{19}g_{19}=0$.
Define
\begin{align*}
 b_k&=\Gamma_k g_k-\Gamma_{k+1}g_{k+1}-e_k g_{10}
          +\ind_{\{k=10\}}E_9g_{10},\\
 \omega&=\gamma D_1,\qquad \normc=\omega+\sum_{k=1}^{18}A_k .
\end{align*}
With $j_{ki}=\Prb_k(i\in K)$, \eqref{start} and \eqref{step} imply
\begin{equation}\label{master}
 \normc R\le\sum_i\left(\omega T_i+
   \sum_{k=1}^{18}[C_{ki}+b_k(j_{ki}-x_i y_i)]\right).
\end{equation}
\end{proposition}
\begin{IEEEproof}
Write $L_s=D(P_{s-1}\Vert P_s)$, $\Delta J_s=J_s-J_{s-1}$.
By \eqref{div}, $I_s-I_{s-1}=g_s\Delta J_s-L_s$.
As $I_0=0$, the sum of $d_k I_k$ equals
$\sum_s D_s(g_s\Delta J_s-L_s)$. For $k\le9$,
\begin{align*}
 D(P_k\Vert P_{10})
 &=I_k-I_{10}+g_{10}(J_{10}-J_k)\\
 &=\sum_{s=k+1}^{10}[L_s+(g_{10}-g_s)\Delta J_s].
\end{align*}
Thus $L_s$ has coefficient $-\Gamma_s$. All $d_k$ are positive.
For $s\le10$,
\[
 \Gamma_s\ge D_{10}-E_9=0.08175476687191>0.
\]
For $s>10$, $\Gamma_s=D_s>0$. Drop $-\Gamma_sL_s$ for $s>1$
and bound $-D_1L_1$ by \eqref{start}. The remaining overlap terms are
\[
 \sum_s\Gamma_s g_s\Delta J_s+\sum_{k\le9}e_k g_{10}(J_{10}-J_k).
\]
Collecting the coefficients of $J_k-J_0$ gives $b_k$.
In particular, $b_{10}=D_{10}g_{10}-D_{11}g_{11}$.
Substitute $J_0=\sum_i x_i y_i$ and bring $\gamma D_1R$ to the
left to get \eqref{master}.
\end{IEEEproof}

Direct addition gives the exact normalization
\begin{equation}\label{normal}
 \normc=1.00672123143622223414468.
\end{equation}
More intermediate fields can reduce the loss from discarding
divergences. They also introduce more unknown coordinate overlaps.
We started the late range with factors $4,4.5,5,5.5,6.5$
and inserted one factor in each gap. With the factors fixed,
we searched jointly for the nine early multipliers $m_k$ and
the late weights. A linear program added constraints from
successive worst cases on finite samples of means and states.
The proof uses the final rational parameters and checks all
means, including those outside the samples.
Adding the two optimality inequalities at successive fields
shows that the total $J_k$ is nondecreasing. Our relaxation lets each
$j_{ki}$ vary independently within the Fr\'echet bounds.

\section{Opposite readings and the first divergence}\label{open}
At a given coordinate we want to couple two bits while preserving
the dependence of each bit on its own history. Demin's opposite readings
\cite[Lemma~2]{D1}, \cite[Lemma~2]{D2} allow us to prescribe such
a coupling at every cut. We use the following form first to reward
overlaps and later to reduce common misses.

\begin{lemma}[Opposite readings]\label{opposite}
Fix two laws on binary words $U,V$ and order the coordinates.
At each pair of strict histories $U_{<i},V_{>i}$ choose a binary
table whose marginals are the original forward transition of
$U_i$ and reverse transition of $V_i$. There is a coupling of
the words under which $U_{<i}$ and $V_{>i}$ are independent and
the chosen table is the conditional law of $(U_i,V_i)$ given
these histories. In this coupling $I(U;V)$ is the sum of the
expected mutual informations of the tables.
\end{lemma}
\begin{IEEEproof}
Draw all of $V$ first. At step $i$ use the column indexed by
$V_i$ in the table for $(U_{<i},V_{>i})$, normalized to mass one,
to draw $U_i$. Before the step, $U_{<i}$ and $V_{\ge i}$ have
their prescribed product law. This holds initially. Thus $V_i$
given the strict histories has its original reverse transition,
and the two current bits have the specified table.
Summing out $V_i$ gives the forward transition of $U_i$,
independent of $V_{>i}$ at fixed $U_{<i}$. This proves the
invariant at the next step and gives the required word marginals.

For each realization of positive probability, divide each sampling probability for $U_i$ by
its original forward transition. The density relative to the
independent word laws is the product of these ratios, each a table
entry divided by the product of its two marginals. Taking expected
logarithms proves the information identity.
\end{IEEEproof}

For means $p,q$ let $\Sigma(p,q)$ be the maximum of
$g_1(z-pq)-I_{\rm bit}$ over binary tables with those means,
where $z$ is the $11$ mass and $I_{\rm bit}$ the table's
mutual information. The independent table gives zero.
The objective equals
\[
 (1-p)h\left(\frac{q-z}{1-p}\right)
 +p h\left(\frac zp\right)-h(q)+g_1(z-pq).
\]
For fixed $q$ this is concave in $(p,z)$. Mixing maximizing tables
preserves feasibility at the mixed mean. Hence $\Sigma$ is concave
in each argument separately. Define
\begin{align}
 G(p,q)&=h(p)+h(q)-\Sigma(p,q)/\gamma,\nonumber\\
 M(x,y)&=\sup_{\substack{\widehat p\perp\widehat q\\
 \E\widehat p=x,\ \E\widehat q=y}}\E G(\widehat p,\widehat q),\label{mean}\\
 T(x,y)&=x(1-y)h(x)+(1-x)y h(y)\nonumber\\
 &\quad+xy\min\{h(x),h(y)\}\narrowonly{\nonumber\\ &\quad}
 +(1-x)(1-y)M(x,y).\label{T}
\end{align}
The supremum ranges over independent random probabilities in
$[0,1]$. Retaining both means can give a smaller bound than the
unconstrained maximum of $G$.

\begin{proposition}\label{opening}
Inequality \eqref{start} holds with $T_i=T(x_i,y_i)$.
\end{proposition}
\begin{IEEEproof}
Draw an auxiliary pair $(X_0,Y_0)$ under $P_0$ and fix it.
Put $X_0\setminus Y_0$ first, the complement of $X_0\cup Y_0$
in the middle, and $Y_0\setminus X_0$ last. Place each site in
$X_0\cap Y_0$ in the first group if $h(x)\le h(y)$ and in the last
otherwise. Break ties within groups by index.

Use Lemma~\ref{opposite} with the uniform laws of $X,Y$ and a
maximizing table for $\Sigma$ at each cut. Write $P^*$ for the
coupling at the fixed template. Under $P^*$ the two predictions
$\widehat p_i,\widehat q_i$ of a one are independent with means
$x_i,y_i$. Thus $\E\widehat p_i\widehat q_i=x_i y_i$.
Subtracting \eqref{div} at $P^*$ from its value at $P_0$ gives
\begin{align*}
 D(P_0\Vert P_1)-D(P^*\Vert P_1)
 &=g_1(\E_{P^*}|K|-J_0)-D(P^*\Vert P_0)\\
 &=\sum_i\E\Sigma(\widehat p_i,\widehat q_i).
\end{align*}
The entropy chains in the two orders sum to $R$. Consequently
$R-D(P_0\Vert P_1)/\gamma\le\sum_i\E G(\widehat p_i,\widehat q_i)$.

In the first group the reverse history contains the entire
exterior of $X_0$. That projection determines $Y$, so
$h(\widehat q_i)=0$ and Jensen's inequality gives a cost at most
$h(x)$. The forward argument gives $h(y)$ in the last group.
In the middle apply \eqref{mean} before mixing over templates,
which could destroy independence. The template average gives \eqref{T}.
\end{IEEEproof}

\section{Two observations of common zeros}\label{early}
Fix $k\le9$, abbreviate $f=f_k$, $r=r_k$, $\eta=\eta_k$
and put $\delta=1-1/f$. The identity
$|K|=|X^c\cap Y^c|+|X|+|Y|-n$ lets us reward common zeros
by absorbing the other factors into the row and column weights.
Mark each common zero independently with probability $\delta$,
forming $M_0$. At $f=3$ this is the complement of the random
superset in \cite[p.~4]{FH}. Each unmarked common zero now has
factor $f(1-\delta)=1$. Each marked site forces a zero in both
words. These separate restrictions make $X,Y$ independent
given~$M_0$.

Fix a first mark of positive probability. On the remaining sites
write $U=X^c\setminus M_0$, $V=Y^c\setminus M_0$. For fixed $V$,
the projection $U_V$ determines $U$, since $V\setminus U=X\setminus Y$.
Likewise $V_U$ determines $V$ for fixed $U$. These statements hold
on the Cartesian product of the supports. This allows us to
condition further and then draw from the two new marginals
independently, even if the draws leave the conditioning event.

\subsection{A projection test on two subsets}
In this section $u,v$ denote the conditional probabilities of
$i\in U,i\in V$ at the fixed first mark. Set $z=uv$. Fix an order
of the sites. On $V_i=1$ let $p_i$ be the probability of $U_i=1$
given $V$ and all earlier bits of $U$ on $V$. Define $q_i$ by
exchange. The entropy increments
\[
 \alpha_i=v\,\E[h(p_i)\mid V_i=1],\quad
 \alpha_i'=u\,\E[h(q_i)\mid U_i=1]
\]
sum to $H(U)$ and $H(V)$ since, for example,
$H(U)=H(U\mid V)=H(U_V\mid V)$. Zero weights give zero terms.
On positive-probability branches, independence gives
$\E[p_i\mid V_i=1]=u$ and $\E[q_i\mid U_i=1]=v$.

We can test both chains against a partial observation of $U\cap V$.
The observation may use a different subset in each direction.
For $\lambda_0=1/3$ put
\[
 \Lambda(c,d)=\inf_{s\in\mathbb R}
 [c\ell(s)+\lambda_0d\ell(-s/\lambda_0)].
\]
Choose arbitrary subset indicators $\xi_i,\psi_i\in\{0,1\}$,
allowing overlap. Suppress $i$ and set
\begin{align*}
 L&=1+\lambda_0+\lambda_0\xi+\psi,\quad
 L'=1+\lambda_0+\xi+\lambda_0\psi,\\
 C&=(1+\lambda_0)(\xi+\psi)h(z)\\
 &\quad+\Lambda(v-\xi z,u-\xi z)+\Lambda(u-\psi z,v-\psi z).
\end{align*}
\begin{lemma}\label{split}
For any two subsets, $\sum_i(L_i\alpha_i+L'_i\alpha'_i)\le\sum_i C_i$.
\end{lemma}
\begin{IEEEproof}
Let $B=U\cap V\cap\{i:\xi_i=1\}$. Given $V$ its chain conditions
on fewer earlier bits than the full projection chain. Thus
$H(B\mid V)\ge\sum_i\xi_i\alpha_i$. Likewise
$H(B\mid U)\ge\sum_i\xi_i\alpha'_i$.

At each fixed $B$ draw $\widetilde U,\widetilde V$ independently
from the two conditional marginals. Write $u'_i,v'_i$ for their
means. Recovery gives $H(\widetilde U)=
H(\widetilde U_{\widetilde V}\mid\widetilde V)$ under this product
law. For fixed $\widetilde V$ use subadditivity on \emph{all}
of $\widetilde V$, including sites with $\xi_i=0$. Sites in $B$
cost zero because both bits there are one. Averaging and adding
the transposed bound with weight $\lambda_0$ gives
\begin{align*}
 &H(\widetilde U)+\lambda_0 H(\widetilde V)\narrowonly{\\ &\quad}
 \le\sum_{i\notin B}[v'_ih(u'_i)+\lambda_0u'_ih(v'_i)]\\
 &\quad\le\sum_{i\notin B}[v'_i\ell(s_i)+\lambda_0u'_i\ell(-s_i/\lambda_0)] .
\end{align*}
The terms in $s_i u'_i v'_i$ cancel by \eqref{code}. Choose
$s_i$ before observing $B$. Averaging off $B$ replaces $v',u'$
by $v-\xi z,u-\xi z$, since both conditional means equal one on
$i\in B$. On the left use
$H(U\mid B)=H(U)+H(B\mid U)-H(B)$ and its transpose.
Taking infima in the slopes and using
$H(B)\le\sum_i\xi_i h(z_i)$ gives
\begin{align*}
 &H(U)+\lambda_0 H(V)+\sum_i\xi_i(\alpha'_i+\lambda_0\alpha_i)\\
 &\quad\le\sum_i[(1+\lambda_0)\xi_i h(z_i)
           +\Lambda(v_i-\xi_i z_i,u_i-\xi_i z_i)] .
\end{align*}
Add the reverse test with subset $\psi$. Both tests use the same
order, so the increments collect as claimed.
\end{IEEEproof}

\subsection{A second observation}
Still at fixed $M_0$, retain each site of $U\cap V$ independently
with probability $r$, forming $N_0$. In the chain for
$H(N_0\mid V)$, revealing the true earlier projection in addition
to its thinned past can only decrease entropy. Given this projection
the earlier coins carry no further information about $U_i$.
The new coin is independent, so
$H(N_0\mid V)\ge\sum_i v_i\,\E[h(rp_i)\mid V_i=1]$.
Use the symmetric bound for $H(N_0\mid U)$. Also
$H(N_0)\le\sum_i h(rz_i)$ and $H(N_0\mid U,V)=\sum_i z_i h(r)$.
By independence,
\begin{align*}
 I(U;V\mid N_0)&=H(N_0\mid U)+H(N_0\mid V)\narrowonly{\\ &\quad}
 -H(N_0)-H(N_0\mid U,V).
\end{align*}

Let $\Phi_t$ be the least concave majorant on $[0,1]$ of
$\phi_t(p)=(1-t)h(p)-h(rp)/r$.
To bound $H(U)+H(V)-I(U;V\mid N_0)/r$, add $\eta$ times
the nonnegative slack in Lemma~\ref{split}. The terms in the first
chain now give $v\,\E[\phi_{\eta L}(p_i)\mid V_i=1]\le v\Phi_{\eta L}(u)$,
and the second chain gives $u\Phi_{\eta L'}(v)$. Thus
\begin{equation}\label{second}
 H(U)+H(V)-I(U;V\mid N_0)/r\le\sum_i S_{00}(u_i,v_i),
\end{equation}
where
\begin{align*}
 S_{00}(u,v)={}&\frac{h(rz)+zh(r)}r\narrowonly{\\ &}
 +\min_{\xi,\psi}\{v\Phi_{\eta L}(u)+u\Phi_{\eta L'}(v)+\eta C\}.
\end{align*}
The minimization separates by site because all pairs of subsets
are allowed with the same $\eta$. Choose them from the means
after fixing $M_0$ and before drawing the remaining words.
For $i\in M_0$ set $u=v=0$, so $S_{00}(0,0)=0$.

\subsection{Why compare with field ten?}
Average over the first mark. Write $z_0=1-x-y+j$ for the original
$00$ mass and $m=1-\delta z_0$. Regard $M_0,N_0$ as two color
classes. Under $P_k$ each common zero independently receives
the first color, the second color or neither with probabilities
$\delta,r/f,(1-r)/f$. In the reference experiment use $P_{10}$
and color the common zeros independently, leaving each uncolored
with probability $1/4$. Divide the other $3/4$ in the same
field-dependent ratio $\delta:(r/f)$. Both laws allow the same
color patterns. In the reference law the factor $4(1/4)$ cancels,
giving independence conditional on both colors. Under $P_k$ the
corresponding factor is $1-r$ and dependence may remain.

Apply the divergence chain rule to the two laws of words and
colors. Taking the words first gives $D(P_k\Vert P_{10})$ plus
the cost of changing the probability of no mark. Conditioning first on the colors and omitting the nonnegative
divergence between the two color laws leaves the divergence of the
conditional word law from a product, averaged over the actual colors.
Subtracting the two nonnegative marginal divergences gives
\begin{equation}\label{colour}
 \begin{aligned}
 I(X;Y\mid M_0,N_0)&\le D(P_k\Vert P_{10})\narrowonly{\\ &\quad}
  +\sum_i z_{0i}\,d((1-r)/f\Vert1/4).
 \end{aligned}
\end{equation}
Choosing $r=1-f/4$ would remove the binary divergence at the price
of fixing the thinning in \eqref{second}. At field one this would
give $0.3125$, whereas Table~\ref{earlyparams} uses $0.36040$.
The latter changes $A_1=d_1$ from $0.0247809731456$ to
$0.028579400709357568$ at the same $e_1$. It also changes
the entropy cost and the normalization across fields.

\begin{proposition}\label{earlycharge}
For each site and field, fix a plane in the moments $u+v,uv$
before sampling $M_0$. Suppose $A+B(u+v)+C'uv\ge S_{00}(u,v)$
on the unit square. Then \eqref{step} holds for $k\le9$ with
\begin{equation}\label{earlyformula}
\begin{aligned}
 C_{ki}/(e_k r)={}&h(\delta z_0)-z_0h(\delta)+Am\narrowonly{\\ &}
 +B(2m-x-y)+C'z_0/f\\
 &+(z_0/r)d((1-r)/f\Vert1/4).
\end{aligned}
\end{equation}
\end{proposition}
\begin{IEEEproof}
Write $R-I_k=I(X,Y;M_0)+H(X,Y\mid M_0)$.
The first term is at most
$\sum_i[h(\delta z_{0i})-z_{0i}h(\delta)]$.
In the second, $U,V$ recode the inputs invertibly at each
$M_0$. Apply \eqref{second}. At each site
\[
 \E[\ind_{\{i\notin M_0\}}(1,u,v,uv)]=(m,m-x,m-y,z_0/f).
\]
For instance, the mass for $u$ is $1-x-\delta z_0$. The last
entry uses independence given $M_0$ and the probability $1/f$
of missing a common zero.
Integrate the plane against these moments and add back the
conditional information with weight $1/r$ using \eqref{colour}.
The factor $e_k r$ then gives exactly the three coefficients
$A_k,d_k,e_k$ in \eqref{step}.
\end{IEEEproof}

\section{Intersection marks and private entropy}\label{marks}
For the remaining word estimates fix $10\le k\le18$,
$f=f_k$ and $\tau=1-1/f$. We now need a mark that either
receiver can simulate. Both differences determine $K$, so retain
each site of $K$ independently with probability $\tau$. Write $L$
for the resulting set. For fixed words $\mathbf{x},\mathbf{y}$
and a set $l$, the joint mass of $(X,Y,L)=(\mathbf{x},\mathbf{y},l)$
is
\begin{equation}\label{product}
 r_f(\mathbf{x})s_f(\mathbf{y})(f-1)^{|l|}
             \ind_{\{l\subseteq\mathbf{x}\}}\ind_{\{l\subseteq\mathbf{y}\}} .
\end{equation}
Indeed $f(1-\tau)=1$. Given any $l$ of positive probability, the
words are independent with posterior laws $\mu_l,\nu_l$.
Bits of the same word can still be dependent. Given either
difference, revealing the inputs adds no information about $L$.

\subsection{What remains to be described}
Write $c_X(l)=H(X\mid L=l)$ and call
$s_X(l)=H(X\mid W,L=l)$ the private entropy of the row.
Define $c_Y(l),s_Y(l)$ by exchanging $X,Y$ and $W,Z$.
Since $W$ specifies $(Y,X_Y)$ and conversely, \eqref{product} gives
\begin{equation}\label{private}
\begin{aligned}
 s_X(l)&=c_X(l)-\E_{Y\sim\nu_l} H_{\mu_l}(X_Y),\\
 s_Y(l)&=c_Y(l)-\E_{X\sim\mu_l} H_{\nu_l}(Y_X).
\end{aligned}
\end{equation}
In the first expectation, evaluate the entropy for a fixed column
under $\mu_l$. This is Costa's projection identity
\cite[eq.~(15)]{Costa} applied to the independent conditional
laws. We will bound the projection entropy using a second column. Put
$c_*=\E[c_X(L)+c_Y(L)]/2$ and define $s_*$ similarly. Then
\begin{equation}\label{balance}
 s_*=\tfrac12[H(X\mid W)+H(Y\mid Z)]=R-I-O .
\end{equation}
The first equality uses the simulation property of $L$. For the
second, $(X,W)$ and $(Y,Z)$ each determine the input pair.

At site $i$ write $a=\mu_L(X_i=1)$, $b=\nu_L(Y_i=1)$.
The state $s$ is $(a,b)$ if $i\notin L$ and a separate symbol
$\Mark$ if $i\in L$. Assign $\Mark$ the values $a=b=1$.
Write $\pi=\pi_i$ for the state law and
$\unm F=\E_\pi[\ind_{\{s\ne\Mark\}}F(s)]$ for its unnormalized
integral off the mark. Conditional independence gives
$\E_\pi(a,b,ab)=(x,y,j)$, and $\pi(\Mark)=\tau j$. Hence
\begin{equation}\label{mom}
 \unm(1,a,b,ab)=(1-\tau j,\ x-\tau j,\ y-\tau j,\ (1-\tau)j).
\end{equation}

\subsection{A four-coordinate example}\label{four}
Let $\X=\{\varnothing,\{1,2,3\}\}$ and
$\B=\{\varnothing,\{1,2,4\}\}$. Positions 3 and 4 identify the two
words. For $f=4$, $P_{10}$ has diagonal entries $2/5$ and
off-diagonal entries $1/10$, as its cross-product ratio is $4^2$
and both marginals are uniform. The mark is empty with probability
$3/5+(2/5)/16=5/8$. Given an empty mark, each word is nonempty
with probability $1/5$. At site 1 the ordinary state $(1/5,1/5)$
therefore has mass $5/8$. The ordinary state $(1,1)$ has mass
$3/40$ from marking only site 2, and $\Mark$ has mass $3/10$.
Merging the last two states would change \eqref{mom}.
Two independent repetitions mark site 1 twice with probability
$(3/10)^2=9/100$. Repeating only the marking coins on one input
pair would give $(2/5)(3/4)^2=9/40$.

\subsection{The cost of revealing the mark}
To bound $c_*$, compare two marks that differ at one site. Define
\begin{align*}
 F_f(z)&=(1+(f-1)z)h\left(\frac{(f-1)z}{1+(f-1)z}\right),\\
 M_f(a,b)&=bF_f(a)+aF_f(b).
\end{align*}
The entropy perspective makes $F_f$ concave on $z\ge0$,
so $M_f$ is separately concave.
\begin{lemma}\label{edge}
At every late field,
\begin{equation}\label{edges}
 2c_*\le R-2I+\sum_i\left[2j h(\tau)-\unm M_f(a,b)\right].
\end{equation}
\end{lemma}
\begin{IEEEproof}
For $i\notin l$, the ratio of the masses of $l\cup\{i\}$ and $l$
is $(f-1)ab$ by \eqref{product}. With $Y$ also fixed, it is
$(f-1)aY_i$. A zero denominator implies zero numerator.
Two masses $m,md$ contribute $m(1+d)h(d/(1+d))$ to the weighted
entropy of choosing between them. Pairing the mark sets in this
way and averaging over $Y$ under $\nu_l$ gives
$H(L_i\mid L_{-i},Y)=\unm bF_f(a)$, where $L_{-i}$ records all
other marks. Summing gives a lower bound on $H(L\mid Y)$ since
the chain rule conditions on fewer marks. Likewise
$H(L\mid X)\ge\sum_i\unm aF_f(b)$.
Substitute $H(L\mid X,Y)=\sum_i jh(\tau)$ into~the~identity
\begin{align*}
 H(X\mid L)&=H(X\mid Y,L)\\
 &=H(X)-I-H(L\mid Y)+H(L\mid X,Y)
\end{align*}
and add the transposed identity.
\end{IEEEproof}

\section{Two-way transport}\label{transport}
We want to control $s_*$ in terms of $c_*$. In \eqref{private}
the projection on a column $Y$ saves row entropy. We may describe
the row outside a second column $C$, so this projection helps
most when $Y$ contains many sites outside $C$. The cost comes
from positions missed by both columns.

The parity obstruction in the introduction can occur even for
posterior laws of a recovering pair. Take rows $(r,r,0)$ with
$r\in\{000,011,101,110\}$ and columns $(d,d,d,0,0,0,d)$ with
$d\in\{0,1\}$. Sites 4--6 and site 7 identify the two words.
At any $f>1$ we have $1/2<\Prb(L=\varnothing)<1$, since the
column with $d=0$ forces the empty mark and the other column
allows both outcomes. Given the empty mark, the probability of
a nonzero row is
\[
 q=1-\frac{1}{4\Prb(L=\varnothing)}\in(1/2,3/4).
\]
Symmetry and uniqueness in Lemma~\ref{gibbs} give mean $2q/3<1/2$
at each of the first three sites. With two copies of this row law,
a single site can avoid $11$ entirely. Yet both rows are nonzero
with probability at least $2q-1$ under any coupling, and then they
share a one. At fixed marginals the $00$ and $11$ masses differ
by a constant. Thus the sitewise minima for common misses are
incompatible as well.

Fix two marks $l,l'$. Couple the rows optimally and use them
to construct a column coupling. Two deductions reduce the cost
of describing the columns. One comes from better row projections,
the other from reducing the number of common column misses.

\subsection{Local prices}
Take $0\le t\le1$ and $\lambda\ge0$. We use Lemma~\ref{edge}
to pay for a fraction $t$ of row entropy. The weight $\lambda$
prices the two column entropies.
At one site write $s=(a,b),s'=(a',b')$ for the row and column
means at $l,l'$, using $(1,1)$ for $\Mark$. The independent
common-miss probabilities are $C_X=(1-a)(1-a')$ and
$C_Y=(1-b)(1-b')$. Write $\xi=(1-b-t)_+$, $\xi'=(1-b'-t)_+$
and define the baseline
\[
 D_Y^0=\tfrac12[h(a)(1-b')\xi+h(a')(1-b)\xi'] .
\]
For independent columns, summing these terms bounds the average
of the two row tests from above. The subscript names the side coupled.

A $Y$ \emph{cut} is any pair of independent, finitely supported
random variables $U,V\in[0,1]$ of means $b',b$. The predictions
for the two columns given their strict histories will supply
such cuts. The local optimization also allows cuts that no
reading order realizes. At predictions $u,v$, lowering the $11$ mass from $uv$ to $(u+v-1)_+$ also
lowers the $00$ mass by $k_0(u,v)=\min\{uv,(1-u)(1-v)\}$.
Set $K_Y=\E k_0(U,V)$ and define
\begin{equation}\label{cutdefs}
\begin{aligned}
 L_Y&=\E_U\min\{(1-U)\xi,\E_V k_0(U,V)\},\\
 L'_Y&=\E_V\min\{(1-V)\xi',\E_U k_0(U,V)\},\\
 g_Y&=\lambda\E[h(U)+h(V)]\narrowonly{\\ &\quad}
   -\tfrac12[h(a)L_Y+h(a')L'_Y],\\
 F_Y(r)&=\max_{Y\ {\rm cuts}}(g_Y-rK_Y),\qquad r\ge0 .
\end{aligned}
\end{equation}
The two minima come from taking the positive part of each
projection cost in Section~\ref{projectiontests}. The term $rK_Y$ credits fewer common misses at price $r$.
For $X$, swap $a,b$ and $a',b'$ and take a separate cut.

\begin{lemma}\label{fixed}
The maxima in \eqref{cutdefs} exist. The equations
\begin{equation}\label{fp}
 B_Y=F_Y(B_X),\qquad B_X=F_X(B_Y)
\end{equation}
have a unique nonnegative solution. With $H_Y=h(b)+h(b')$ and
$H_X=h(a)+h(a')$, we have $B_Y\le\lambda H_Y$ and
$B_X\le\lambda H_X$.
\end{lemma}
\begin{IEEEproof}
Fix the support of $U$ and the law of $V$. The objective is
convex in the masses of $U$, since $L_Y$ is linear and $L'_Y$
is a sum of minima of affine functions with nonnegative weights.
A maximum on this mass and mean polytope occurs at a vertex.
Three positive masses would admit a nonzero perturbation in both
directions preserving total mass and mean. Thus we may reduce $U$
to two points without decreasing the objective, then do the same
for $V$. The locations and mixing weights with the stated means
form a compact set and the objective is continuous there.

Independence gives
\[
 \begin{aligned}
 0\le L_Y,L'_Y\le K_Y&\le\min\{bb',C_Y\}\narrowonly{\\ &}
 \le\sqrt{b(1-b)b'(1-b')}\le\tfrac14.
 \end{aligned}
\]
As a maximum of affine functions with slopes in $[-1/4,0]$,
$F_Y$ is nonincreasing and $1/4$-Lipschitz. Predictions supported
on $\{0,1\}$ give zero. Jensen's inequality bounds the entropy
term by $\lambda H_Y$. The same holds for $X$. Thus the
simultaneous map is a contraction of $[0,2\lambda]^2$ in the
maximum norm, and all nonnegative solutions lie in that square.
\end{IEEEproof}

Put
\begin{equation}\label{psi}
 \Psi(s,s')=\tfrac12(D_Y^0+D_X^0+C_XB_Y+C_YB_X).
\end{equation}
Independent row templates both miss the site with probability
$C_X$. The site then falls in the middle block, where $B_Y$
bounds the net cost of the two column bits. Each common column
miss saved earns $B_X$. Equation~\eqref{GX} measures the gain
over independent rows.

Interchanging the cut variables shows symmetry in $s,s'$.
If either state is $\Mark$ or the ordinary $(1,1)$, then
$\Psi=0$.

\subsection{A bound for four word laws}
The inequality uses only the cancellative condition. Let $l,l'$ now label any two pairs
of laws $(\mu_l,\nu_l)$ and $(\mu_{l'},\nu_{l'})$ on the same
row and column families $\X,\B$.
Set $c_X(l)=H(\mu_l)$, $c_Y(l)=H(\nu_l)$ and define the
residuals $s_X(l),s_Y(l)$ by the right sides of \eqref{private}.
Use the same definitions at $l'$ and denote averages by bars,
for example $\bar s_X=(s_X(l)+s_X(l'))/2$.
At site $i$ form $s_i,s'_i$ from the corresponding bit means.

Under $\mu_l\otimes\nu_l$, the residual $s_X(l)$ is
$H(X\mid Y,X_Y)$. For a recovering pair it equals $H(X\mid W)$
under this law. Cancellativity alone permits a difference.
For the two families of three singletons in Section~\ref{pre} with
uniform inputs, $s_X(l)=2/3$, whereas $H(X\mid W)=2/3+(\log 3)/3$.
An empty difference leaves the common singleton unknown.

\begin{theorem}[Two-way transport]\label{sim}
Suppose every row is determined by its projection outside any
fixed column and conversely. For the four laws above, any
$0\le t\le1$ and any $\lambda\ge0$,
\begin{equation}\label{dettransport}
 (1+2\lambda)\frac{\bar s_X+\bar s_Y}{2}
 \le t\frac{\bar c_X+\bar c_Y}{2}+\sum_i\Psi(s_i,s'_i).
\end{equation}
In particular, at each late field of a recovering pair,
\begin{equation}\label{transportineq}
 (1+2\lambda)s_*\le t c_*+\sum_i\E_{\pi_i\otimes\pi_i}\Psi .
\end{equation}
\end{theorem}

\subsection{Optimal rows and feasible columns}
Fix $l,l'$. We first draw two row templates, then couple the
columns in the order they specify. Fresh rows test the projections
after the columns have been drawn.

Write $\Pi(\mu_l,\mu_{l'})$ for the couplings of the row laws.
For templates $T_0,T_1$ put
\begin{equation}\label{GX}
 G_X=\max_{\Gamma\in\Pi(\mu_l,\mu_{l'})}
 \sum_i B_{Yi}\big[C_{Xi}-\Prb_\Gamma(T_{0i}=T_{1i}=0)\big].
\end{equation}
Define $G_Y$ for $\nu_l,\nu_{l'}$ with weights $B_{Xi}$ and
baseline $C_{Yi}$. Both optima exist by compactness and are
nonnegative by independent sampling. All weights are fixed
before any word is drawn.

Draw the templates from a coupling attaining $G_X$. At fixed templates, order
the sites in three blocks, breaking ties by index,
\[
 \underbrace{T_1}_{\mathcal P}\ ,\qquad
 \underbrace{[n]\setminus(T_0\cup T_1)}_{\midset}\ ,\qquad
 \underbrace{T_0\setminus T_1}_{\mathcal S}.
\]
Read $Y^1\sim\nu_{l'}$ forward and $Y^0\sim\nu_l$ backward.
The superscripts label the two columns. Use Lemma~\ref{opposite}
with minimum $11$ mass at every cut. Each column retains its
prescribed law at fixed templates, while their joint law can
depend on both templates.

For fixed $T=(T_0,T_1)$ the histories in this order are
independent at each cut. The predictions
\begin{align*}
 U_i&=\Prb(Y^1_i=1\given Y^1_{<i},T),\narrowonly{\\}\wideonly{&}
 V_i&=\Prb(Y^0_i=1\given Y^0_{>i},T)
\end{align*}
thus give a cut of means $b'_i,b_i$. Compute $K_{Yi}(T),L_{Yi}(T)$
and $L'_{Yi}(T)$ under this product law. Mixing over $T$ need
not preserve independence. Given the histories, the probability
of a common miss is \mbox{$(1-U_i)(1-V_i)-k_0(U_i,V_i)$}.
Its mean at fixed $T$ is $C_{Yi}-K_{Yi}(T)$.
Averaging over $T$ gives a feasible coupling of the whole
columns, with gain
\begin{equation}\label{GY}
 \widehat G_Y=\sum_i B_{Xi}\E_T K_{Yi}(T)\le G_Y .
\end{equation}
We keep this coupling for both projection tests and suppress $T$
in the cut quantities.

\subsection{Testing the two row projections}\label{projectiontests}
With the templates and columns drawn, take a fresh row of law
$\mu_l$ independently of all four words. At each realization of the columns set
\[
 \mathcal R_i=\{j<i:Y^1_j=0\},\qquad
 \Delta_i=H_{\mu_l}(X_i\mid X_{\mathcal R_i}).
\]
Here $<$ refers to the chosen order. At fixed templates,
$\Delta_i$ depends only on the forward column prefix, since the
entropy averages over the earlier row bits. It lies in $[0,h(a_i)]$. We have
\begin{align*}
 c_X(l)&=\sum_i(1-Y^1_i)\Delta_i,\\
 H_{\mu_l}(X_{Y^0})&\ge H_{\mu_l}(X_{Y^0\setminus Y^1})\\
 &\ge\sum_i Y^0_i(1-Y^1_i)\Delta_i .
\end{align*}
The first line uses recovery outside $Y^1$. The chain in the
second conditions on a subset of $\mathcal R_i$. Subtracting
as in \eqref{private} gives
\[
 s_X(l)-t c_X(l)
 \le\sum_i\E[(1-Y^1_i)(1-Y^0_i-t)\Delta_i].
\]

The increment $\Delta_i$ can depend on $U$. For example, in
Section~\ref{four} take both marks empty and $T_1$ nonempty.
At site 2, $U=Y^1_1$ and $\Delta_2=h(1/5)Y^1_1$, since the
first row bit was read precisely when $Y^1_1=0$.

Hold the forward prefix fixed and average the reverse history and both current bits.
The reverse prediction $V$ still has mean $b$. The coefficient
of $\Delta_i$ is $z=(1-U)(1-b-t)-\E_V k_0(U,V)$.
Use $z\Delta_i\le z_+h(a_i)$ and
\[
 z_+=(1-U)\xi-\min\{(1-U)\xi,\E_V k_0(U,V)\}.
\]
Averaging the forward prefix gives at most
$h(a)[(1-b')\xi-L_Y]$. For a fresh row of law $\mu_{l'}$
read backwards outside $Y^0$ and project onto $Y^1$. The same
conditional tables give $h(a')[(1-b)\xi'-L'_Y]$. Averaging the
tests and then the templates yields
\begin{equation}\label{projtest}
 \bar s_X-t\bar c_X\le
 \sum_i\left(D_{Yi}^0-\tfrac12\E_T[h(a_i)L_{Yi}+h(a'_i)L'_{Yi}]\right).
\end{equation}

\subsection{Recovering column entropy in the middle block}
The first block $\mathcal P=T_1$ already reveals the projection
of $Y^1$ onto $T_1$. Since $\mathcal P\cup\midset$ contains
$T_0^c$, its projection determines $Y^1$. Thus the middle
increments sum to $H_{\nu_{l'}}(Y^1\mid Y^1_{T_1})$.
In reverse, $\mathcal S\cup\midset=T_1^c$ determines $Y^0$.
The corresponding sum is
\[
 H_{\nu_l}(Y^0\mid Y^0_{\mathcal S})\ge H_{\nu_l}(Y^0\mid Y^0_{T_0})
\]
since $\mathcal S\subseteq T_0$. Average the forward entropy
over $T_1$ and the \emph{lower bound} on the reverse entropy
over $T_0$. By \eqref{private},
\begin{equation}\label{middle}
 2\bar s_Y\le\E_T\sum_{i\in\midset}\E[h(U_i)+h(V_i)] .
\end{equation}

\begin{IEEEproof}[Proof of Theorem~\ref{sim}]
Write $A_X=\bar s_X-t\bar c_X+2\lambda\bar s_Y$ and
$D_Y=\sum_i(D_{Yi}^0+C_{Xi}B_{Yi})$. Add $\lambda$ times
\eqref{middle} to \eqref{projtest} and subtract $\widehat G_Y$.
Apart from $D_Y^0$, the cost at a middle site for fixed $T$ is
$g_Y-B_XK_Y\le F_Y(B_X)=B_Y$. Outside the middle only
nonpositive terms remain. Thus
\begin{align*}
 A_X-\widehat G_Y
 &\le\sum_iD_{Yi}^0+\E_T\sum_{i\in\midset} B_{Yi}\\
 &=D_Y-G_X .
\end{align*}
The equality uses optimality in \eqref{GX}, since the middle
sites are precisely the common row misses.

Keep the four laws and prices fixed. Exchange the roles of
rows and columns and start afresh with an optimal column coupling.
The resulting row coupling has gain $\widehat G_X$ and gives
$A_Y-\widehat G_X\le D_X-G_Y$. By \eqref{GY} and its reverse,
the gaps $\Delta_Y=G_Y-\widehat G_Y$ and
$\Delta_X=G_X-\widehat G_X$ are nonnegative. Adding the
directional inequalities gives
\[
 A_X+A_Y\le D_X+D_Y-\Delta_X-\Delta_Y .
\]
Each construction requires optimality only on its starting
side. Dropping both gaps and dividing by two gives
\eqref{dettransport}. Two independent repetitions of the marking
experiment give the state law $\pi_i\otimes\pi_i$ at site $i$.
Averaging gives \eqref{transportineq} even for dependent sites.
\end{IEEEproof}

\subsection{Why the reverse construction matters}
In Section~\ref{four} take both marks empty and the parameters
of field ten. At each of sites 1 and 2, symmetry gives
$B_X=B_Y=B$. Trying $U=V=1/5$ in \eqref{cutdefs} gives
$(1+1/25)B\ge(2\lambda-1/25)h(1/5)>0$.
The two columns can make their nonempty events disjoint.
This reduces their common-miss probability from $16/25$ to
$3/5$ at each shared site. The other two sites have zero price
or zero gain, so $G_Y=2B/25$.

The coupling constructed in \eqref{GY} has $\widehat G_Y=0$
for every template order. Each column repeats a single bit at
sites 1, 2 and 4.
At every such cut at least one of the two histories already
reveals that bit in its own word. Thus $k_0(U,V)=0$.
Starting the reverse experiment with optimal columns thus
leaves a gap $\Delta_Y=2B/25$ in the combined inequality.

For comparison, sample the two templates independently in each
direction. Keep both projection tests and the middle block,
but omit the comparison \eqref{GY}. The middle now costs at
most $F_Y(0)$ per site and contains site $i$ with probability
$C_{Xi}$. After exchanging roles and adding, we get
\eqref{dettransport} with $B_Y,B_X$ in \eqref{psi} replaced by
$F_Y(0),F_X(0)$. Denote this cost by $\Psi_0$. Since both
functions are nonincreasing, $\Psi\le\Psi_0$. Section~\ref{gainexample}
computes the difference for the example above.

\section{Coupling the outputs in the same order}\label{replace}
Using \eqref{balance} in \eqref{transportineq} puts $(1+2\lambda)O$
on the right. Our next bound has $O/2$ on the same side.
Section~\ref{savings} combines the two before expanding $O$.
To see what a replacement column reveals about a row, we couple
the \emph{differences} in the same order, prescribing only
their individual laws under $P_k$.

\subsection{Two cells and a replacement}
Couple $Z$ and a copy $W'$ of $W$. Decode $X,K$ from $Z$ and
$Y',K'$ from $W'$. The crossed pair $(X,Y')$ is legal, so
\[
 \widetilde Z=X\setminus Y',\qquad
 \widetilde W=Y'\setminus X
\]
recover $X$ and $Y'$, respectively. Here full recovery in
\eqref{dec} matters because the receivers do not know the other
word. Complete the two original cells by drawing $Y$ given $Z$
and $X'$ given $W'$ from their $P_k$ conditionals, with separate
randomness. Each cell has law $P_k$. Mark $K=X\cap Y$ and
$K'=X'\cap Y'$ with fresh, independent coins. Here the two
cells can be dependent, and so can their marks $L,L'$.

We can describe the replacement difference by describing the
word it identifies and then the remaining uncertainty. Thus
\begin{equation}\label{res}
\begin{aligned}
 H(X\mid W)&=H(\widetilde Z\mid W,L)-H(\widetilde Z\mid Z),\\
 H(X\mid Y)&=H(\widetilde Z\mid Y)-H(\widetilde Z\mid Z).
\end{aligned}
\end{equation}
Indeed $H(X\mid W,L)=H(X\mid W)$ since $W$ determines $K$.
Either $(X,W)$ or $(X,Y)$ determines the first cell.
Given that cell and any of its marking coins, the law of $W'$
depends only on $Z$. Hence in either chain the entropy left
after specifying $X$ is $H(\widetilde Z\mid Z)$.
The same argument in the second cell gives
\begin{equation}\label{resback}
\begin{aligned}
 H(Y'\mid Z')&=H(\widetilde W\mid Z',L')-H(\widetilde W\mid W'),\\
 H(Y'\mid X')&=H(\widetilde W\mid X')-H(\widetilde W\mid W'),
\end{aligned}
\end{equation}
where $Z'=X'\setminus Y'$. The difference $\widetilde W$
uses $X$, but the conditioning word in the last line is $X'$.
For example, take $\X=\{\varnothing,\{1,2\}\}$ and
$\B=\{\{1\}\}$, with independent $Z,W'$. Site 2 identifies the
row. Now $\widetilde W$ is nonempty precisely when $X$ is empty,
so $H(\widetilde W\mid X)=0$. In the last line of \eqref{resback} both entropies on the right
are one bit. Their difference is zero, as $Y'$ is constant.

\subsection{Upper bounds for the positive entropies}
We bound the four positive terms on the right by subadditivity.
All slopes are fixed at each site before drawing the words.
Subscripts 1 and 2 here label the two directions. Partition the
event that the replacement bit is one according to whether the
original bit was outside or inside the intersection,
\begin{align*}
 E_1&=\{\widetilde Z_i=1,Y_i=0\},&
 R_1&=\{\widetilde Z_i=1,K_i=1\},\\
 E_2&=\{\widetilde W_i=1,X'_i=0\},&
 R_2&=\{\widetilde W_i=1,K'_i=1\}.
\end{align*}
For $E_1$ the affine code \eqref{code} of slope $s_1$ costs
$(1-y)\ell(s_1)+s_1\Prb(E_1)$ when only $Y$ is given.
With $W,L$ known, we may keep just $Y,L$ to bound this exterior
entropy. At $Y_i=0$ the probability of $\widetilde Z_i=1$ given
$Y,L$ is at most $a$, since $\widetilde Z\subseteq X$ and
$X,Y$ are independent given $L$. Thus we may replace the
constant by $\unm(1-b)h_{s_1}(a)$, where
\[
 h_s(z)=\max_{0\le t\le z}\{h(t)-st\}.
\]
For $R_1$ use slope $s_1^K$ on the known event $K_i=1$ when
given $W,L$. On $Y_i=1,K_i=0$ the bit is zero. With only $Y$
known we must allow all of $Y_i=1$, using slope $s_1^{\rm opp}$.
The constant terms therefore carry masses $j$ and $y$.
In direction two the opposing word is $X'$.

Put $\bar s_r=(s_r^K+s_r^{\rm opp})/2$ for $r=1,2$.
Averaging the two codes within each direction and summing
over directions gives the following exterior and interior
constants. We include two arbitrary multiples of $j$ in the
second and subtract them below using conditional predictions.
\begin{equation}\label{clipped}
\begin{aligned}
 \mathcal P_i={}&\tfrac12\unm\big[(1-b)(h_{s_1}(a)+\ell(s_1))\\
 &\qquad+(1-a)(h_{s_2}(b)+\ell(s_2))\big],\\
 \mathcal Q_i={}&\tfrac12[j\ell(s^K_1)+y\ell(s^{\rm opp}_1)
             +j\ell(s^K_2)+x\ell(s^{\rm opp}_2)]\\
 &+(\lambda^K_1+\lambda^K_2)j .
\end{aligned}
\end{equation}

\subsection{A coupling that preserves both predictions}\label{sequential}
At the pair of strict prefixes $\mathcal H=(Z_{<i},W'_{<i})$ put
$u=\Prb(Z_i=1\given Z_{<i})$, $v=\Prb(W'_i=1\given W'_{<i})$.
The identities \eqref{res} and \eqref{resback} allow any
coupling. From now on generate each bit pair in order using
a table with these marginals and $11$ mass $p$ chosen from the
histories. This preserves the entire conditional future on
either side. For each suffix $z$,
\[
 \Prb(Z_{>i}=z\given\mathcal H,Z_i,W'_i)
 =\Prb(Z_{>i}=z\given Z_{\le i}).
\]
Indeed, sum the joint path probability over future $W'$ bits
starting at the last step. Each remaining $Z$ transition uses
only its own prefix. Their product gives the right side.
The same argument applies to $W'$. The two futures can be dependent.

Write $\alpha=u-p$, $\beta_0=v-p$, $d=1-u-v+p$ and
\begin{align*}
 \vartheta&=\Prb(K_i=1\given Z_{<i},Z_i=0),\\
 \varphi&=\Prb(K'_i=1\given W'_{<i},W'_i=0).
\end{align*}
Although $K_i$ is a function of all of $Z$, it may still be
hidden at this step. The prediction property keeps $\vartheta$
unchanged when we also reveal the other prefix and current bit.
Likewise for $\varphi$. In the $00$ branch let $\kappa$ be the
conditional probability that both intersection bits are one.
Given $\mathcal H$, the joint table with rows $Z_i=1$, $K_i=1$,
neither, and columns $W'_i=1$, $K'_i=1$, neither, is
\begin{equation}\label{table}
 \begin{pmatrix}
 p&\alpha\varphi&\alpha(1-\varphi)\\
 \beta_0\vartheta&d\kappa&d(\vartheta-\kappa)\\
 \beta_0(1-\vartheta)&d(\varphi-\kappa)&d(1-\vartheta-\varphi+\kappa)
 \end{pmatrix}.
\end{equation}
Here $0\le\vartheta,\varphi\le1$ and
$(\vartheta+\varphi-1)_+\le\kappa\le\min(\vartheta,\varphi)$.
Use compatible values on null branches. Read off the probabilities
$\varepsilon_r,\iota_r$ of $E_r,R_r$ and the two intersection
probabilities $k_r$, all conditional on $\mathcal H$,
\begin{align*}
 \varepsilon_1&=\alpha(1-\varphi),&
 \iota_1&=d(\vartheta-\kappa),& k_1&=(1-u)\vartheta,\\
 \varepsilon_2&=\beta_0(1-\vartheta),&
 \iota_2&=d(\varphi-\kappa),& k_2&=(1-v)\varphi .
\end{align*}
In particular $\E k_1=\E k_2=j$. In the example of
Section~\ref{four}, draw $Z$ and $W'$ independently from their
respective marginals under $P_{10}$. Reading site 1 first gives
$u=v=1/10$,
$\vartheta=\varphi=4/9$ and $\kappa=16/81$. This gives
$\varepsilon_1=1/20$, $\iota_1=1/5$ and $k_1=2/5$.

\subsection{How much entropy to subtract}
The negative terms of \eqref{res} and \eqref{resback} reward
a coupling that leaves uncertainty about the replacement.
For a binary gate open with probability $t$, suppose success
has probability $z$ given an open gate and is impossible otherwise.
The information between gate and success is
$\mathcal J(t,z)=h(tz)-t h(z)$.

\begin{lemma}\label{deduct}
For the sequential coupling of Section~\ref{sequential} let
\begin{align*}
 C_1&=u\mathcal J(\alpha/u,1-\varphi)\\
    &\quad+(1-u)\vartheta\mathcal J(d/(1-u),1-\kappa/\vartheta),\\
 C_2&=v\mathcal J(\beta_0/v,1-\vartheta)\\
    &\quad+(1-v)\varphi\mathcal J(d/(1-v),1-\kappa/\varphi),
\end{align*}
with zero-weight terms omitted. Then
$H(\widetilde Z\mid Z)\ge\sum_i\E C_1$ and
$H(\widetilde W\mid W')\ge\sum_i\E C_2$.
\end{lemma}
\begin{IEEEproof}
Since $Z,W'$ determine $\widetilde Z$, expand
$H(\widetilde Z\mid Z)=I(\widetilde Z;W'\mid Z)$ along $W'$.
At site $i$ keep only $\widetilde Z_i$ in the information term.
With $\mathcal H_i^+=(\mathcal H,Z_i,K_i)$ we have
\begin{align*}
 &I(\widetilde Z_i;W'_i\mid Z,W'_{<i})\\
 &=H(W'_i\mid Z,W'_{<i})-H(W'_i\mid Z,W'_{<i},\widetilde Z_i)\\
 &\ge H(W'_i\mid\mathcal H_i^+)-H(W'_i\mid\mathcal H_i^+,\widetilde Z_i).
\end{align*}
The first entropy is unchanged because
$W'_i\perp Z_{>i}\mid(\mathcal H,Z_i)$ and $K_i$ is a function of
$Z$. The second can only increase as we discard information.

In row one of \eqref{table}, $\widetilde Z_i$ can be one only if
$W'_i=0$, an event of probability $\alpha/u$. The success
probability there is $1-\varphi$. In row two these probabilities
are $d/(1-u)$ and $1-\kappa/\vartheta$. In the last row the
bit is zero. This gives $\E C_1$ as the last difference.
Transposing the table gives the other bound.
\end{IEEEproof}

For the current pair of histories put
\begin{equation}\label{fee}
 F_{\rm hist}=\sum_{r=1}^2
 (s_r\varepsilon_r+\bar s_r\iota_r-\lambda^K_r k_r-C_r).
\end{equation}
Summing the left sides of \eqref{res} and \eqref{resback} gives
$2(R-I-O)+(R-2I)=3R-4I-2O$. At each site the slopes contribute
$2s_r\E\varepsilon_r+2\bar s_r\E\iota_r$ in direction $r$,
and the corresponding deduction is at least $2\E C_r$. Dividing the sum by four gives
\begin{equation}\label{rep}
 \tfrac34R-I\le\tfrac12 O+
 \tfrac12\sum_i[\mathcal P_i+\mathcal Q_i+\E F_{\rm hist}].
\end{equation}
The multipliers $\lambda^K_r$ cancel in expectation by
$\E k_r=j$. They allow us to price the two conditional
intersection probabilities separately.

\subsection{A constraint on the two pasts}\label{corr}
The local calculation will optimize over histories. Treating
their two predictions as arbitrarily dependent can be costly.
Fix a cap $0<\sigma\le1$ at each site before drawing the words.
Read in order of nondecreasing cap and impose
\begin{equation}\label{cap}
 uv\le p\le\min\{u,v,uv+\sigma\sqrt{u(1-u)v(1-v)}\}.
\end{equation}
The independent table is always admissible. The next bound is
the binary sequential case of the maximal correlation inequality
of Beigi and Gohari \cite[arXiv v4, Appendix~A, Lemma~6]{BG}.
We give the argument to make the role of the two marginals explicit.

\begin{lemma}\label{past}
If $F,G$ depend on the respective strict pasts at a site of cap
$\sigma$, then, for $q_\sigma(s,z)=\sigma(s^2+z^2)+2sz$,
\[
 \E q_\sigma(F,G)\ge q_\sigma(\E F,\E G).
\]
\end{lemma}
\begin{IEEEproof}
Write $F-\E F$ as a sum of differences
$\Delta_m F=\E[F\mid Z_{\le m}]-\E[F\mid Z_{<m}]$ for $m<i$,
and similarly for $G$ on $W'$. Given both preceding histories,
each difference is centered because each transition uses its
own marginal. Thus cross terms at distinct times vanish.
At a common time each difference is a multiple of its centered
bit, with zero increment for a constant bit. By \eqref{cap}
the absolute conditional covariance is at most the earlier cap
times the product of the conditional standard deviations.
All earlier caps are at most $\sigma$. Cauchy--Schwarz in the
expectation and then in the sum gives
$|\Cov(F,G)|\le\sigma\sqrt{\Var(F)\Var(G)}$.
The claim follows from $2rs\le r^2+s^2$.
\end{IEEEproof}

\subsection{A correction with no quadratic overlap term}
Use $U_0=3/5$, $V_0=4/5$, $0\le\zeta\le U_0$ and
$D_0=U_0-\zeta$. The predictors
\begin{align*}
 P&=U_0u+\zeta k_1,& Q&=V_0v,\\
 m&=\E P=U_0x-D_0j,& l&=\E Q=V_0(y-j)
\end{align*}
each use only one past since $k_1=(1-u)\vartheta$.
They permit a correction involving $2PQ$ while leaving
$V_0m-D_0l$ independent of $j$. Take a reference triple
$(x_0,y_0,j_0)$ and evaluate $m_0,l_0$ by the same formulas.
Put
\begin{align*}
 A_0&=\sigma m_0+l_0,\qquad B_0=m_0+\sigma l_0,\\
 c_0&=\sigma(D_0^2+V_0^2)+2D_0V_0>0,\qquad
 \chi_\sigma=(1-\sigma^2)/c_0,\\
 Z_*&=U_0V_0(x-x_0)-D_0V_0(y-y_0).
\end{align*}
For $s=m-m_0$ and $z=l-l_0$, $V_0s-D_0z=Z_*$. Expanding gives
\begin{align*}
 q_\sigma(s,z)
 &=\frac{[(\sigma D_0+V_0)s+(D_0+\sigma V_0)z]^2}{c_0}\\
 &\quad-\chi_\sigma(V_0s-D_0z)^2 .
\end{align*}
The first square enters $-q_\sigma(m,l)$ with a negative sign.
Drop it and apply Lemma~\ref{past} to obtain
\begin{equation}\label{correction}
\begin{aligned}
 0&\le \E q_\sigma(P,Q)-q_\sigma(m,l)\\
  &\le \E q_\sigma(P,Q)+L_{\rm phys}+\chi_\sigma Z_*^2,\\
 L_{\rm phys}&=q_\sigma(m_0,l_0)-2A_0m-2B_0l .
\end{aligned}
\end{equation}
We can add the upper expression with any multiplier $\rho\ge0$.
This adds a nonnegative term for any admissible law. It can decrease a
subsequent maximum over relaxed local data, since a candidate
pair of histories need not satisfy the constraint in expectation.
Setting $\rho=0$ ignores this information. The surviving square
is free of $j$, so we retain affine dependence on the overlap.

\section{Combining the two couplings}\label{savings}
\subsection{The late-field inequality}
Use $t=\theta_k/w_k$ and $\lambda=p_k/w_k$ in
Theorem~\ref{sim}. Here $p_k$ is the weight in
Table~\ref{lateparams}. The joint mass $p$ in \eqref{cap}
belongs to a separate experiment. The two experiments meet
through $O$, which depends only on the output marginals.

Write $(\nu_k/2)\mathcal P_i=\unm U_{\rm rep}(a,b)$ and define
\begin{equation}\label{urep}
\begin{aligned}
 U_{\rm rep}(a,b)={}&\tfrac{\nu_k}4\big[(1-b)(h_{s_1}(a)+\ell(s_1))\\
                     &\qquad +(1-a)(h_{s_2}(b)+\ell(s_2))\big].
\end{aligned}
\end{equation}
The cost at a pair of histories is
\begin{equation}\label{vhist}
 V_{\rm hist}=\tfrac{o_k}2[h(u)+h(v)]
          +\tfrac{\nu_k}2[F_{\rm hist}+\rho q_\sigma(P,Q)] .
\end{equation}
Collect the remaining terms as
\begin{align*}
 L_0+X_0x+Y_0y+J_0^{\rm rep}j
    &=\tfrac{\nu_k}2(\mathcal Q_i+\rho L_{\rm phys}),\\
 K_{\rm sq}&=\tfrac{\nu_k}2\rho\chi_\sigma .
\end{align*}
The first line defines four affine coefficients at the site.

\begin{proposition}\label{latecharge}
For $10\le k\le18$, \eqref{step} holds with
\begin{equation}\label{lateformula}
\begin{aligned}
 C_{ki}={}&w_k\E_{\pi_i\otimes\pi_i}\Psi+\theta_k jh(\tau)\\
 &+\unm\big[U_{\rm rep}(a,b)-\tfrac{\theta_k}2 M_f(a,b)\big]\\
 &+\E V_{\rm hist}+K_{\rm sq}Z_*^2\\
 &+L_0+X_0x+Y_0y+J_0^{\rm rep}j .
\end{aligned}
\end{equation}
Choose the site parameters of Section~\ref{replace} before sampling
and use a common order of nondecreasing caps.
\end{proposition}
\begin{IEEEproof}
Multiply \eqref{transportineq} by $w_k$ and use \eqref{balance}.
This gives $(w_k+2p_k)(R-I-O)$ on the left. Bound $\theta_k c_*$
on the right by \eqref{edges}. The coefficients of $R$ on the
left and $I,O$ on the right are now $w_k+2p_k-\theta_k/2$,
$w_k+2p_k-\theta_k$ and $w_k+2p_k$, respectively.
Add $\nu_k$ times \eqref{rep} and use \eqref{correction} with
weight $\nu_k\rho/2$ at each site. This gives \eqref{weights}.
Finally $O=\tfrac12\sum_i\E[h(u_i)+h(v_i)]$ by the two chains
in the replacement order.
\end{IEEEproof}

\subsection{What the transport prices save}
The only term in \eqref{lateformula} using two posterior samples
is $\Psi$. Replacing the two prices by their entropy upper bounds
in Lemma~\ref{fixed} would increase $\Psi$ by
\begin{equation}\label{save}
 S(s,s')=\tfrac12[C_X(\lambda H_Y-B_Y)+C_Y(\lambda H_X-B_X)] .
\end{equation}
This nonnegative saving vanishes if either partner is marked.
For two independent states $\E(\Psi+S)=\E_\pi P_{\rm base}(s;x,y)$,
where
\begin{equation}\label{base}
\begin{aligned}
 &P_{\rm base}(s;x,y)\narrowonly{\\ &\quad}
 =(1-y)h(a)[\tfrac12(1-b-t)_++\lambda(1-b)]\\
 &\qquad+(1-x)h(b)[\tfrac12(1-a-t)_++\lambda(1-a)] .
\end{aligned}
\end{equation}
For example, the two contributions to $\E D_Y^0$ use
$\E(1-b')=1-y$, and
$\E(C_Y H_X)=2(1-y)\E[(1-b)h(a)]$. Here independence holds
between samples. The two means within one sample may be dependent.

Only a weighted sum of the prices enters $S$. Trial prices
bound this sum without iterating~\eqref{fp}.

\begin{lemma}[Eliminating the fixed point]\label{dual}
For any two cuts put
\[
 R_Y=\frac{C_X-C_YK_X}{1-K_XK_Y},\qquad
 R_X=\frac{C_Y-C_XK_Y}{1-K_XK_Y}.
\]
Then $0\le R_Y\le C_X$, $0\le R_X\le C_Y$ and
\begin{equation}\label{dualvalue}
 C_XB_Y+C_YB_X=\max_{{\rm two\ cuts}}(R_Yg_Y+R_Xg_X).
\end{equation}
If $r_X,r_Y\ge0$ and $F_Y(r_X)\le\lambda H_Y-d_Y$,
$F_X(r_Y)\le\lambda H_X-d_X$, then
\begin{equation}\label{trial}
\begin{aligned}
 2S\ge{}& C_X\min\{\lambda H_Y-r_Y,d_Y\}\narrowonly{\\ &}
        +C_Y\min\{\lambda H_X-r_X,d_X\}.
\end{aligned}
\end{equation}
\end{lemma}
\begin{IEEEproof}
The determinant is at least $15/16$. Since $K_X\le C_X$,
$K_Y\le C_Y$ and $C_X,C_Y\le1$, both numerators are nonnegative.
The upper bounds follow from
\[
 R_Y+K_XR_X=C_X,\qquad R_X+K_YR_Y=C_Y.
\]
Multiply $g_Y\le B_Y+K_YB_X$ by $R_Y$ and the transposed inequality
by $R_X$. Adding gives one direction of \eqref{dualvalue}.
Choose maximizing cuts separately in \eqref{fp} at the fixed point
to attain equality.

Put $\delta_Y=(\lambda H_Y-d_Y-r_Y)_+$ and define $\delta_X$
by exchange. At every pair of cuts,
$g_Y\le r_Y+K_Yr_X+\delta_Y$ and
$g_X\le r_X+K_Xr_Y+\delta_X$. Weight and add as above.
Bound the residuals by $C_X\delta_Y+C_Y\delta_X$ and apply
\eqref{dualvalue}. Subtracting from the entropy upper bounds
gives \eqref{trial}.
\end{IEEEproof}

\subsection{A potential for each state}
Directly averaging $S$ would require the unknown law $\pi$ twice.
We seek a lower bound whose dependence on the second state uses
only its known moments. Define
\begin{equation}\label{moment}
\begin{aligned}
 m(s)&=(1,a-.26,b-.45,ab-\ind_{\{s=\Mark\}}/\tau),\\
 \bar m&=(1,x-.26,y-.45,0).
\end{aligned}
\end{equation}
Equation \eqref{mom} gives $\E m=\bar m$. The two shifts merely
center the coordinates. The last entry has mean zero since
$\pi(\Mark)=\tau j$. In the example of Section~\ref{four} the
three terms give \mbox{$1/40+3/40-1/10=0$}.

\begin{lemma}\label{potential}
Let $\mathcal G$ be a finite set of states including $\Mark$.
Suppose potentials $\ell_s\in\mathbb R^4$ for $s\in\mathcal G$
satisfy, for all $s,s'\in\mathcal G$,
\begin{equation}\label{pair}
 \tfrac12(\ell_s\cdot m(s')+\ell_{s'}\cdot m(s))\le S(s,s').
\end{equation}
For any law supported there with $\E m=\bar m$, two independent
copies satisfy $\E S\ge\E(\ell_s\cdot\bar m)$.
\end{lemma}
\begin{IEEEproof}
At each fixed first state, averaging the first dot product over
its partner gives $\ell_s\cdot\bar m$. The other dot product has
the same overall expectation.
\end{IEEEproof}

The fourth entry can be dropped only after averaging. In
particular $\ell_{\Mark}\cdot\bar m$ can be nonzero. We will
certify \eqref{pair} on a coarse grid, then pass to arbitrary
laws by controlling interpolation of the true saving.

\section{Certifying the potentials}\label{scalar}
\subsection{From two laws to one real variable}
To test \eqref{pair} we need a lower bound on the saving in
\eqref{trial}. Both cut laws could be discretized, but such a
step would introduce an error inside the price equations.
Instead we use the entropy lost when the two predictions vary
about their means.

Fix a $Y$ cut. In this section let $p=b'$, $q=b$, $r=r_X$,
$Z_0=U+V-1$ and $\delta=p+q-1$. Use the parameters of
\eqref{weights}, so $t<1$ and $\lambda>0$. Choose
$0\le A\le h(a)/2$, $0\le A'\le h(a')/2$, with $A=0$
when $q+t\ge1$ and $A'=0$ when $p+t\ge1$.
Reducing the multipliers of $L_Y,L'_Y$ in \eqref{cutdefs}
weakens the deductions. Put
\begin{align*}
 \phi_q(z)&=\max\{0,z,(1-t)z+tq\},\\
 \mathcal L(z)&=rz_++A\phi_q(z)+A'\phi_p(z)\\
 &=\max_i\{s_i(z-\delta)+d'_i\}.
\end{align*}
In the last line we use the affine pieces of $\mathcal L$.

\begin{lemma}\label{scalarbound}
For any real $b_*$ and $0<c\le 2\lambda/\ln2$, a valid $d_Y$
in Lemma~\ref{dual} is
\begin{equation}\label{discount}
 d_Y=\left[(A+A'+r)pq-
        \max_i\left\{d'_i+\frac{(s_i-b_*)^2}{4c}\right\}\right]_+ .
\end{equation}
The analogous formula holds for $d_X$.
\end{lemma}
\begin{IEEEproof}
The identity $k_0(U,V)=UV-(Z_0)_+$ gives
$K_Y=pq-\E(Z_0)_+$. If $q+t<1$, then
\begin{align*}
 &qU-\min\{(1-U)(1-q-t),\E_V k_0(U,V)\}\\
 &\quad=\max\{(1-t)U-(1-q-t),\E_V(Z_0)_+\}\\
 &\quad\le\E_V\phi_q(Z_0).
\end{align*}
Indeed the first argument of the maximum is
$\E_V[(1-t)Z_0+tq]$ by independence. Thus
$L_Y\ge pq-\E\phi_q(Z_0)$ on this branch. Otherwise $A=0$.
Apply the same reasoning to $L'_Y$.

Concavity of $h(z)+2z^2/\ln2$ on $[0,1]$ and independence give
\begin{align*}
 \lambda(H_Y-\E[h(U)+h(V)])
 &\ge c(\Var U+\Var V)\\
 &=c\,\E(Z_0-\delta)^2 .
\end{align*}
Consequently $g_Y-rK_Y$ is at most
\[
 \lambda H_Y-(A+A'+r)pq+\E[\mathcal L(Z_0)-c(Z_0-\delta)^2].
\]
Subtract $b_*(Z_0-\delta)$ inside the expectation at no cost.
For each line complete the square and maximize over $\mathbb R$.
This gives the maximum in \eqref{discount}. Since \mbox{$F_Y(r)\le\lambda H_Y$},
we may replace any negative discount by zero.
\end{IEEEproof}

\subsection{Six lines and two checks}
The slope of $\phi_q$ changes at $-tq/(1-t)$ and $q$.
The increments in slope and in value at $\delta$ are
\[
 (1-t,\ (1-t)(p-1)+q),\qquad (t,\ t(p-1)).
\]
Multiply by $A$ and include the transposed increments with $A'$.
Insert $(r,r\delta)$ at zero. Starting with the zero line, add
these increments in breakpoint order. This yields at most six
lines. Coincident breakpoints can add intermediate supporting
lines through the same point without changing the maximum.

The primary check tests a proposed $b_*$ with directed arithmetic.
A second check minimizes the maximum in \eqref{discount} directly.
At a level $T\ge\max_i d'_i$, admissible values of $b_*$ form
the intersection of intervals centered at $s_i$ with radii
$\sqrt{4c(T-d'_i)}$. Pairwise intersection suffices. For
$d'_i\ge d'_j$ set $h_0=(s_i-s_j)^2$, $d=d'_i-d'_j$.
If $h_0\le4cd$, level $d'_i$ works for this pair. Otherwise
the extra height $z$ solves
$\sqrt{h_0}=2\sqrt c(\sqrt z+\sqrt{z+d})$.
Using the difference of squares gives
$z=(h_0-4cd)^2/(16ch_0)$. Thus the exact optimum for the
given lines is the largest of the individual intercepts and
the pairwise levels
\begin{equation}\label{interval}
 \max(d'_i,d'_j)+\frac{(h_0-4c|d'_i-d'_j|)_+^2}{16ch_0}
 \qquad(h_0>0).
\end{equation}

\subsection{The finite test}
At each late field take the coarse axis
\begin{equation}\label{coarse}
 \mathcal C_t=\{37i/900:0\le i\le18\}
       \cup\{1-t,17/20,19/20,1\}.
\end{equation}
These 23 knots are distinct and in the order listed for all
nine fields. Including $1-t$ puts each interval on one side of
the truncation in \eqref{cutdefs}. The grid $\mathcal G$
consists of $\mathcal C_t^2$ and $\Mark$.
Three collections C, D and E provide different potentials on
these grids. They can favor different ranges of $(x,y)$ because
the objective $\ell_s\cdot\bar m$ depends on these means,
whereas the feasibility test \eqref{pair} does not.
We fitted candidate potentials by linear programming at selected
means, adding violated pair and plane constraints. We rounded
each component to a multiple of $2^{-27}$ and reduced the first
component by a common amount within each field and collection.
Since the first moment is one, this reduces every left side
of \eqref{pair} by exactly that amount.

\begin{lemma}[Finite potential certificate]\label{finitepairs}
All three collections satisfy \eqref{pair} for every late field.
\end{lemma}
\begin{IEEEproof}[Computer-assisted proof]
For each collection and field, list the ordinary states with $b$
varying fastest, then append $\Mark$. The four entries of each
potential are signed integers divided by $2^{27}$. Check the
parameters against Tables~\ref{earlyparams} and~\ref{lateparams},
the knots against \eqref{coarse} and the moment vector against
\eqref{moment}. For each unordered pair, including the diagonal,
bound the sum of the two dot products upwards and $2S$ downwards
using \eqref{trial} and \eqref{discount}. The supplementary proofs
give the rounding rules. Symmetry covers the other order.
All $3\cdot9\cdot530\cdot531/2=3{,}799{,}305$ upper bounds for
the excess are nonpositive. A second calculation using
\eqref{interval} and arbitrary-precision integers verifies every
pair as well.
\end{IEEEproof}

\subsection{The gain over independent templates}\label{gainexample}
Return to either shared site of Section~\ref{four} with both
marks empty. In field ten put $h_*=h(1/5)$. For $0\le r\le1$,
\[
 F_X(r)=F_Y(r)=2\lambda h_*-(h_*+r)/25 .
\]
The constant cut $U=V=1/5$ attains this value, since
$L_Y=L'_Y=K_Y=1/25$. To bound all other cuts use the proof of
Lemma~\ref{scalarbound} with $A=A'=h_*/2$, $c=1$ and $b_*=0$.
Here $t<1/5$ and $2\lambda/\ln2>1$. For every $z$,
\[
 \mathcal L(z)=rz_++h_*\phi_{1/5}(z)\le(z+3/5)^2 .
\]
Indeed the left side vanishes up to $-1/20$ and is at most
$1/25$ from there to zero. For $z\ge0$ it is at most
$2z+1/25\le(z+3/5)^2$. Since $\delta=-3/5$, the quadratic
term in the proof absorbs the entire loss.

Thus $B=B_X=B_Y=25F_Y(0)/26$, since $B\le2\lambda<1$.
The gain $\Psi_0-\Psi$ equals $(16/25)(F_Y(0)-B)=16B/625$.
If either mark is nonempty both costs vanish at this site.
The two marks are empty with probability $25/64$, so the mean
gain per shared site is $B/100$ before multiplication by $w_{10}$.

\section{Two interpolations of the posterior law}\label{interp}
A single grid fine enough for all terms in \eqref{lateformula}
would make the pair test expensive. We use two grids. First move
each ordinary state to a fine grid, bounding $\Psi$ from above.
At these knots write its expectation as the baseline minus the
saving. Only the saving needs a second interpolation, now
\emph{from below} on the smaller grid \eqref{coarse}.
Both arguments use the actual cut optimization, so they apply
regardless of the accuracy of the scalar relaxation in
\eqref{discount}.

\subsection{A change of prior}
Vary $b$ in an interval $[l,r]\subseteq[0,1]$, keeping $a,a',b'$
fixed. Here $l,r$ denote neighboring knots. At a knot the interpolation has zero error. Otherwise
$0<b<1$. Write
\[
 d=r-l,\qquad \alpha=(b-l)/d,\qquad v_b=\alpha(1-\alpha).
\]
Round $b$ to $T=r$ with probability $\alpha$ and to $T=l$
otherwise.
Let $\epsilon=h(b)-\E h(T)$, $\delta_h=[h(l)-h(r)]_+$ and
\begin{align*}
 J(l,r)&=\int_l^r-\log(1-z)\,dz\\
 &=\big[(1-z)\log(1-z)-(1-z)\log e\big]_l^r ,
\end{align*}
where $e$ is the natural base. We use $\Delta f=f(r)-f(l)$,
so $\delta_h=(-\Delta h)_+$ measures the drop in entropy.

Maximizing cuts in \eqref{fp} may change abruptly with $b$.
Fix optimizers at $b$ and construct feasible endpoint trials.
The $X$ laws remain admissible. In the $Y$ cut we must change
the mean of $V$ from $b$ to $z$. Introduce a bit $D$
with $\Prb(D=1\mid V)=V$. Keep the two conditional laws of the
observation $V$ given $D$ and change the prior of $D$ to $z$.
Relative to the original observation law the new weight and new
posterior $V_z$ are
\begin{equation}\label{channel}
 w_z(V)=\frac z b V+\frac{1-z}{1-b}(1-V),\qquad
 w_z(V)V_z=\frac z b V .
\end{equation}
Use any posterior at zero weight. Thus $\E_z V_z=z$.
Keep $U$ independent of the entire experiment. This produces a
feasible trial cut at each endpoint.

\begin{lemma}\label{prior}
For $F(z)=\E_z h(V_z)$ one has
\begin{equation}\label{entropyprior}
 \E F(T)\ge F(b)-\epsilon,\qquad \Delta F\ge-J(l,r).
\end{equation}
For these trial cuts $K_Y(z)$ is concave with secant slopes in
$[-(1-b'),b']$. The secant slopes of $L_Y,L'_Y$ are at most $b'$.
Moreover $L'_Y$ is concave, and $L_Y$ is concave on any interval
whose interior excludes $1-t$. Across the threshold, for every
fixed $\eta\in[0,1]$, the function
\begin{equation}\label{hinge}
 D_Y^0(z)-\tfrac{\eta}2\big[h(a)L_Y(z)+h(a')L'_Y(z)\big]
\end{equation}
is convex on the entire interval.
\end{lemma}
\begin{IEEEproof}
Sample $T$, then the bit with prior $T$, then the observation
through the fixed channel. Its unconditional joint law with the
bit is the original one since $\E T=b$. The Markov chain
$T\to D\to V$ gives
\[
 F(b)-\E F(T)=I(D;T\mid V)=I(D;T)-I(V;T)\le\epsilon .
\]
For the second estimate let $p_1,p_0$ be the conditional observation
laws and $p_z=zp_1+(1-z)p_0$. Differentiating the finite sum of
perspectives for $H_z(D\mid V)$ in the interior gives
\[
 F'(z)=\E_{p_1}[-\log V_z]-\E_{p_0}[-\log(1-V_z)]
      \ge \log(1-z).
\]
Indeed the second expectation is $-\log(1-z)-D(p_0\Vert p_z)$.
Terms of zero conditional mass are omitted. Integration and
continuity give the bound even at $l=0$ or $r=1$.

For each observed $v$ and fixed $u$,
\[
 w_z(v)k_0(u,v_z)=
 \min\left\{\frac z b uv,\frac{1-z}{1-b}(1-u)(1-v)\right\}.
\]
This is concave. Its slopes lie between the slopes of the two
lines, which average to $-(1-b')$ and $b'$.
Let $k_u(z)=\E_z k_0(u,V_z)$. Then $L_Y(z)$ averages the minimum
of $(1-u)(1-z-t)_+$ and $k_u(z)$. The first term is nonincreasing
and is affine on either side of $1-t$. The second is concave with
upper slope $u$. A minimum inherits a common upper slope bound,
and a minimum of concave functions is concave. This proves the
claims about $L_Y$. For $L'_Y$ multiply both arguments of the
minimum by $w_z(v)$ before averaging over the original $v$.
The first becomes $(1-z)(1-v)\xi'/(1-b)$, and the second is the
average over $U$ of the displayed perspective. The second term has upper slope $b'v/b$ before averaging
over $v$. Thus the upper slope after averaging is at most $b'$,
with concavity everywhere.

For the unprimed term of \eqref{hinge} write
$A_u(z)=(1-u)(1-z-t)_+$. The unprimed term equals
$h(a)/2$ times the expectation over $U$ of
\[
 (1-\eta) A_u(z)+\eta\max\{0,(1-u)(1-z-t)-k_u(z)\}.
\]
Both summands are convex. The primed direct term is affine and
$-L'_Y$ is convex. This proves the convexity in~\eqref{hinge}.
\end{IEEEproof}

\subsection{Comparing a fixed optimizer with endpoint trials}
Use $R_X(z),R_Y(z)$ of Lemma~\ref{dual} for the trial cuts.
Keep $B_X,B_Y$ fixed at the original solution at $b$.
The signed residuals of the price equations are
\begin{align}
 \delta_Y(z)&=g_Y(z)-B_XK_Y(z)-B_Y,\nonumber\\
 \delta_X(z)&=g_X(z)-B_YK_X-B_X\narrowonly{\nonumber\\ &}
             =-\tfrac12 L_X[h(z)-h(b)] .
 \label{residual}
\end{align}
The last equality
holds because the $X$ cut laws, their thresholds and $K_X$ are
fixed. Write $D^0=D_X^0+D_Y^0$. From \eqref{dualvalue} at the
endpoints, using the trial cuts as competitors,
\begin{equation}\label{compare}
\begin{aligned}
 &2\E\Psi(T)-2\Psi(b)\narrowonly{\\ &\quad}
 \ge \E[D^0(T)-D^0(b)]\\
 &\qquad+\E[R_X(T)\delta_X(T)+R_Y(T)\delta_Y(T)] .
\end{aligned}
\end{equation}
Indeed the terms with the old prices collect as
$C_Y(T)B_X+C_XB_Y$, whose mean is the original sum by affinity.
Only the one varying argument has been displayed in $\Psi$.

Put $M_X=\min(aa',C_X)$ and $H_*=(h(a)+h(a'))/2$.
Subtracting the two endpoint equations for $R_X,R_Y$ gives
\begin{align*}
 (1-K_XK_Y(r))\Delta R_X&=-(1-b')d-R_Y(l)\Delta K_Y,\\
 \Delta R_Y&=-K_X\Delta R_X .
\end{align*}
By Lemma~\ref{prior} the first right side lies in $[-d,0]$.
Since $K_X\le M_X\le1/4$, we obtain
\begin{equation}\label{variation}
 \begin{aligned}
 &0\le-\Delta R_X\le16d/15,\qquad 0\le\Delta R_Y\le4d/15,\\
 &\Delta \delta_Y\ge-\lambda J(l,r)-d b'(H_*+B_X).
 \end{aligned}
\end{equation}
For the last estimate, the $U$ entropy is constant, the $V$ entropy
uses \eqref{entropyprior}, and each of the three deductions uses
its upper slope bound. For functions of $T$ we have the exact rule
$\Cov(f(T),g(T))=v_b\Delta f\,\Delta g$.

\begin{proposition}[Fine interpolation]\label{finelemma}
On every interval, including one crossing $1-t$,
\begin{equation}\label{fineexact}
\begin{aligned}
 &2\Psi(b)-2\E\Psi(T)\narrowonly{\\ &\quad}
 \le\epsilon\big[\tfrac12(1-a')(1-a-t)_++\lambda C_X\big]\\
 &\qquad+\tfrac4{15}v_b d[2M_X\delta_h+
 \lambda J(l,r)+d b'(H_*+2\lambda)].
\end{aligned}
\end{equation}
\end{proposition}
\begin{IEEEproof}
Separate the two expected products in \eqref{compare} into products
of means and covariances. The change of $D_X^0$ in expectation
is $-\epsilon(1-a')(1-a-t)_+/2$, and $\E \delta_X=L_X\epsilon/2\ge0$.
Use \eqref{hinge} with the constant $\eta=\E R_Y(T)$.
Since $\delta_Y(b)=0$, the terms from $D_Y^0$ and the two $L$ deductions
in $\eta\E \delta_Y$ have nonnegative combined change. The $-B_X K_Y$
term also has nonnegative change by concavity of $K_Y$.
The loss on the entropy term is at most $\eta\lambda\epsilon$
by \eqref{entropyprior}, with $\eta\le C_X$.
The $X$ covariance can be negative only when $h$ drops, by
\eqref{residual} and $\Delta R_X\le0$. Its loss is at most
$v_b(16d/15)M_X\delta_h/2$. For the $Y$ covariance use
\eqref{variation} and $B_X\le2\lambda$. Adding the two losses gives the last line
of \eqref{fineexact}.
\end{IEEEproof}

\begin{proposition}[Coarse interpolation]\label{coarselemma}
If $1-t$ is not interior to the interval, then
\begin{equation}\label{coarseexact}
\begin{aligned}
 \E S(T)-S(b)
 &\le\tfrac8{15}M_Xv_b d\narrowonly{\\ &\quad{}}\cdot
 [\delta_h/2+\lambda J(l,r)+d b'(H_*+2\lambda)].
\end{aligned}
\end{equation}
\end{proposition}
\begin{IEEEproof}
Subtracting the two costs in \eqref{save} and using
\eqref{compare} gives
\[
 2[S(b)-\E S(T)]\ge C_X\lambda\epsilon
                +\E[R_X(T)\delta_X(T)+R_Y(T)\delta_Y(T)].
\]
The direct terms cancel, $C_Y$ is affine and only $H_Y$ has
an entropy loss. Both clipped deductions are now concave.
Thus $\E \delta_Y\ge-\lambda\epsilon$. Using
$\E R_Y=C_X-K_X\E R_X$ and $\E \delta_X=L_X\epsilon/2$, the right
side is at least
\[
 (\lambda K_X+L_X/2)\E R_X\,\epsilon
 +v_b\Delta R_X\big[-L_X\Delta h/2-K_X\Delta \delta_Y\big].
\]
Drop the nonnegative first term. By \eqref{variation} and
$L_X\le K_X\le M_X$, the bracket is at most
$M_X[\delta_h/2+\lambda J(l,r)+d b'(H_*+2\lambda)]$.
Since $\Delta R_X\le0$, the claimed lower bound follows.
Thus the entropy chord error has canceled.
\end{IEEEproof}

In \eqref{fineexact} the direct terms offset the kink at $1-t$
via \eqref{hinge}. They cancel from the saving, so \eqref{coarseexact}
can fail across the kink. Section~S5-C of the supplementary
proofs gives an example.

\subsection{From single splits to a one-state bound}
For adjacent knots $l,r$ the chord $L_h$ of $h$ satisfies, for $l\le z\le r$
and any $0<q<1$,
\begin{equation}\label{chord}
 0\le h(z)-L_h(z)\le\max\{d(l\Vert q),d(r\Vert q)\}.
\end{equation}
Indeed the difference between the code in \eqref{code} and the chord
is affine and takes the two displayed endpoint values. Assign to
each knot an allowance $\epsilon_z$ at least as large as the two
adjacent interval bounds, using only the existing side at endpoints.
Unbiased splitting of a probability $z$ to a neighboring knot
$\widehat z$ gives $h(z)\le\E[h(\widehat z)+\epsilon_{\widehat z}]$.

Use the fine axis
\[
 \mathcal F=\{i^2/32768,\ 1-i^2/32768:0\le i\le128\}.
\]
Its 257 knots are densest near zero and one, where the entropy
has the greatest curvature.
Round the four coordinates of an ordinary state pair independently
conditional on their original values. Keep a marked state unchanged.
Each split preserves the moments in \eqref{mom}, including the product
because the other coordinate is held fixed. The two copies stay
independent. Denote the rounded law by $\widehat\pi$. For each fine
interval let $\epsilon_{lr}$ be a chord bound, for example the
allowance at its left endpoint, and put
\begin{equation}\label{finefee}
\begin{aligned}
 e_{\rm fine}=2\max_{[l,r]}\big\{&(\tfrac12+\lambda)\epsilon_{lr}\\
 &+\tfrac d{15}[\delta_h/2+\lambda J(l,r)+d(1+2\lambda)]\big\}.
\end{aligned}
\end{equation}
Indeed $v_b\le1/4$, $M_X\le1/4$, and $b',H_*\le1$ in
\eqref{fineexact}. By symmetry this estimate applies to all four coordinates
of a state pair. It bounds twice the loss in $\Psi$, so the four
splits contribute a factor of $4/2=2$. When a partner is marked the loss is zero.
Thus
\[
 \E_{\pi\otimes\pi}\Psi\le
 \E_{\widehat\pi\otimes\widehat\pi}\Psi+(1-\tau j)e_{\rm fine},
\]
where we used $(1-\tau j)^2\le1-\tau j$.

For $b$ between consecutive \emph{coarse} knots define
\begin{equation}\label{coarsefee}
\begin{aligned}
 &A_b=\delta_h/2+\lambda J(l,r),\qquad B_b=d(1+2\lambda),\\
 &T_c(b)=\tfrac{16}{15}v_b d\max\{A_b,(1-\tau)(A_b+B_b)\}.
\end{aligned}
\end{equation}
Set $T_c$ to zero at knots. For an ordinary state $s$ write
$\widetilde\ell_s$ for the bilinear interpolant of its four
neighboring potential vectors. At $\Mark$ keep $\ell_{\Mark}$.

\begin{corollary}\label{coarseavg}
For any of the three collections,
\begin{equation}\label{coarseavgf}
 \E_{\widehat\pi\otimes\widehat\pi} S
 \ \ge\ \E_{\widehat\pi}
 \big[\widetilde\ell_s\cdot\bar m-xaT_c(b)-ybT_c(a)\big].
\end{equation}
\end{corollary}
\begin{IEEEproof}
Split the two fine states to the coarse grid independently in
each coordinate, preserving means. Every interval permits
\eqref{coarseexact}. For the split of $b$, use $M_X\le aa'$,
$H_*\le1$ and zero loss for a marked partner. The loss is at most
\[
 \tfrac8{15}a v_b d\,a'\ind_{\{s'\ne\Mark\}}(A_b+b'B_b).
\]
At any intermediate step the partner still has the moments
\eqref{mom} and is independent of the first state. The expectation
of its factor is
\[
 (x-\tau j)A_b+(1-\tau)jB_b
 \le x\max\{A_b,(1-\tau)(A_b+B_b)\}
\]
by maximizing an affine expression at $j=0,x$. This includes $x=0$.
If $a$ has already been split, its linear factor averages back to
the fine value conditional on the fine state. The split of $b'$
doubles the averaged fee, giving $xaT_c(b)$. The two other splits
give $ybT_c(a)$. At the resulting coarse states use Lemmas
\ref{potential} and \ref{finitepairs}. Conditional expectation of
their potential given the fine state is the stated interpolant.
\end{IEEEproof}

\section{From distributions to rectangles}\label{physical}
At a given site we must control three pairs of probabilities.
The posterior means $(a,b)$ and the output predictions $(u,v)$
are random. Each pair will be averaged out using a plane. The
original word means $(x,y)$, common to all fields, remain as
the two variables of the final polynomial. We call these the
physical means.

\subsection{Two grids with different roles}
At an ordinary fine state define
\begin{equation}\label{postprice}
\begin{aligned}
 U_f(a,b;x,y)={}&w_k[P_{\rm base}(s;x,y)-\widetilde\ell_s\cdot\bar m\\
          &\quad+xaT_c(b)+ybT_c(a)+e_{\rm fine}]\\
 &-\tfrac{\theta_k}2 M_f(a,b)+U_{\rm rep}(a,b)\\
 &+\tfrac{\nu_k}4(\epsilon_a+\epsilon_b).
\end{aligned}
\end{equation}
Use $P_{\Mark}(x,y)=-w_k\ell_{\Mark}\cdot\bar m$ at the mark.
The bracket follows from \eqref{base}, \eqref{finefee} and
\eqref{coarseavgf}. The term $-M_f$ is separately convex and
increases on average under unbiased rounding. Also $h_s-h$ is
convex. Up to $q=1/(1+2^s)$ it equals $-sz$, and above $q$ it
equals $\ell(s)-h(z)$ with matching derivative at $q$. Thus
the interpolation loss for $h_s$ is bounded by the entropy loss.
Each multiplier $1-b$ or $1-a$ is affine in the other coordinate
and lies in $[0,1]$. Independent rounding gives the last allowance.
Consequently, for the chosen code,
\begin{align*}
 &w_k\E\Psi+\unm[U_{\rm rep}-\tfrac{\theta_k}2 M_f]\\
 &\qquad\le\E_{\widehat\pi}
 [\ind_{\{s\ne\Mark\}} U_f(a,b;x,y)]+\tau j P_{\Mark}(x,y).
\end{align*}

Use a second copy of $\mathcal F^2$ for histories. Choose a
feasible $p$ in \eqref{cap} at each knot pair and interpolate
bilinearly on each cell. This fixes the sampling rule before
we couple the outputs. Interpolation preserves the four
nonnegative cell masses and $p\ge uv$. Since $\sqrt{z(1-z)}$
is concave, the upper expression in \eqref{cap} is separately
concave and the upper cap also holds.

Keep the actual values of $\vartheta,\varphi,\kappa$ in
\eqref{table} fixed during interpolation. For fixed $t$,
$z\mapsto\mathcal J(z,t)$ is concave. The negatives of its
perspectives in Lemma~\ref{deduct} are convex in the corresponding
masses, which are separately affine in $u,v$ on each cell.
The remaining terms of \eqref{fee} are separately affine.
In $q_\sigma(P,Q)$ the two arguments are affine in their
respective variables, so this term is separately convex.
We can now enlarge to a supremum over the hidden probabilities
at each knot. Hence $\E V_{\rm hist}$ is at most the expectation
on the rounded grid of
\begin{equation}\label{historyprice}
 \begin{aligned}
 &\tfrac{o_k}2[h(u)+h(v)+\epsilon_u+\epsilon_v]\narrowonly{\\ &\quad}
 +\tfrac{\nu_k}2
     \sup_{\vartheta,\varphi,\kappa}[F_{\rm hist}+\rho q_\sigma(P,Q)] .
 \end{aligned}
\end{equation}
The range is the one following \eqref{table}, including on
null branches. Appendix~\ref{latent} bounds this supremum.
The rounding coins are independent given the two pasts. The
pasts themselves may be dependent, and the rounded means are
$x-j,y-j$.

\subsection{A strategy for one rectangle}
Fix a rectangle $D=[x_l,x_h]\times[y_l,y_h]$ with positive
widths. Choose one potential collection for the whole rectangle.
Its four corners use the same coordinate orientation. At each
corner $c=(x_c,y_c)$ and late field select the replacement
parameters and five slopes for the planes below.

For \eqref{correction} take $(x_0,y_0)=(x_c,y_c)$. To decode the
reference overlap, use the replacement key stored at this corner.
It is the available key nearest $500(y_c-x_c)$, with ties in
table order. Read row $k-10$ starting at zero, quantize the
stored overlap to the nearest multiple of $1/8192$, and call
the result $j_{\rm ref}$. Shift from the table's reference mean
$0.365$ to the corner mean,
\[
 j_0=\operatorname{clip}\big(j_{\rm ref}+(x_c+y_c)/2-0.365\big),
\]
where clipping projects onto
$[\max(0,x_c+y_c-1),\min(x_c,y_c)]$. This chooses the expansion
point for the quadratic. The true overlap $j$ remains a variable.

At a fixed state all terms in \eqref{postprice} except the
code-dependent $U_{\rm rep}$ are affine in $x,y$. Evaluate
them and $P_{\Mark}$ at the strategy corner. We justify this
substitution under an average below. Form two planes
\begin{equation}\label{planes}
 A+Ba+Cb+Fab,\qquad H+Vu+Pv
\end{equation}
dominating the resulting prices in \eqref{postprice} and
\eqref{historyprice} on their respective grids. The letters
in \eqref{planes} denote local coefficients. The first plane
acts on $(a,b,ab)$ and the second on $(u,v)$. Given slopes
$B,C,F,V,P$, recompute both intercepts by maximizing the price
minus the nonconstant part on all $257^2$ nodes of each grid.

For example, use $G_0=2^{15}$, $S_0=2^{23}$, node coordinates
$a_i/G_0,b_j/G_0$, upper prices $U_{ij}/S_0$ and slopes
$B'/S_0,C'/S_0,F'/S_0$. Then
\begin{equation}\label{intercept}
 A=\frac{\max_{i,j}
  \{G_0^2 U_{ij}-G_0(B'a_i+C'b_j)-F'a_i b_j\}}{S_0G_0^2}.
\end{equation}
For $H$ omit the mixed term and cancel one $G_0$.
The check needs only domination, regardless of how the slopes
were found.

Integrate the two planes with the \emph{true} moments
\eqref{mom} and the output means. Their sum contributes
\begin{align*}
 &A(1-\tau j)+B(x-\tau j)+C(y-\tau j)\\
 &\qquad+F(1-\tau)j+H+V(x-j)+P(y-j).
\end{align*}
Including the scalar terms in \eqref{lateformula} and the marked
price gives, apart from the residual square,
\begin{equation}\label{corner}
 \begin{aligned}
 L_c(x,y,j)={}&A+H+L_0+(B+V+X_0)x\narrowonly{\\ &}
 +(C+P+Y_0)y+\eta_c j,\\
 \eta_c={}&J_0^{\rm rep}-V-P-\tau(A+B+C)\narrowonly{\\ &}
 +(1-\tau)F+\theta_k h(\tau)+\tau P_{\Mark}(x_c,y_c).
 \end{aligned}
\end{equation}
In particular the ordinary constant carries mass $1-\tau j$
and the marked price carries mass $\tau j$.

\subsection{Why the corner average is valid}
Let $\alpha_c(x,y)$ be the product of the two linear endpoint
weights of corner $c$. First draw a strategy corner at each site
and late field with these probabilities. Condition on the
\emph{entire vector} of choices. For each field fix the local coding parameters,
order the sites by the selected caps and couple the outputs in
that order. Complete the cells as in Section~\ref{replace}.
Each original cell still has law $P_k$. The crossed pair $(X,Y')$
and the histories can depend on the choices. For every vector
the two entropy sums give $2O$, and each history plane integrates
with means $x-j,y-j$. Apply these planes before averaging
over the choices.

The transport and mark terms depend only on the field law and
its mark. At each fine state, averaging the affine parts of
\eqref{postprice} over the corners gives exactly their values
at the true $(x,y)$. This includes the potential and the coarse
error terms. The same holds for $P_{\Mark}$. These equalities
precede outward rounding. The replacement code, in contrast,
is the one chosen at the realized corner. Thus the posterior
plane can combine these costs \emph{under the average}, even
though substituting one corner for the true means need not
give a bound by itself.

For a fixed strategy corner $c$ the residual square
$K_{{\rm sq},c}Z_{*,c}^2$ is separately convex in $x,y$.
Bound it by its bilinear interpolant $Q_c$ at the four vertices.
Here the evaluation vertex may differ from the strategy corner.
Write $d_x=U_0V_0$ and $d_y=-(U_0-\zeta_c)V_0$ at corner $c$.
Then $Z_{*,c}=d_x(x-x_c)+d_y(y-y_c)$ and
\begin{align*}
 Q_c=K_{{\rm sq},c}\big[&Z_{*,c}^2+d_x^2(x-x_l)(x_h-x)\\
                    &+d_y^2(y-y_l)(y_h-y)\big].
\end{align*}
The added variances cancel the pure quadratic terms.
Including the overlap term from \eqref{master}, we obtain
\begin{equation}\label{box}
\begin{aligned}
 B_{D,k}(x,y,j)={}&\sum_c\alpha_c(x,y)[L_c(x,y,j)+Q_c(x,y)]\narrowonly{\\ &}
 +\widetilde b_k(j-xy)+\delta_k .
\end{aligned}
\end{equation}
Here $|b_k-\widetilde b_k|\le\delta_k$ and $|j-xy|\le1$.

\subsection{Ordering the means}
At each site we can name the two sides so that $x\le y$.
Theorem~\ref{sim} is applied to the original families first.
The resulting $\Psi$ and $M_f$ are invariant under exchange
of the two sides. For the replacement experiment transpose the
local table by taking $p^\top(u,v)=p(v,u)$, exchange the two
directional codes and apply the first predictor to the other
past. In the original coordinates the predictors are now
$U_0v+\zeta k_2$ and $V_0u$. Lemma~\ref{past} still applies,
with the same cap. Both directional costs have equal weights.
The opening and common-zero tests are symmetric. Thus the
local relabeling preserves the original words and the common
order within each field. For a rectangle crossing the diagonal,
retain all four corners in this orientation, including any with
$x_c>y_c$.

Use the rational bound $B_{D,0}$ of Appendix~\ref{initial} for
$\omega T$ and the nine early terms, including overlaps. In
each late field use upper node prices for the intercepts.
Bound the code lengths in $\mathcal Q_i$ and $h(\tau)$ in
\eqref{corner} from above since their multipliers are nonnegative.
The allowance $\delta_k$ in \eqref{box} covers either sign of
$j-xy$. With the rounding rules of Section~S3-C, $B_{D,k}$
henceforth denotes this fixed rational upper polynomial. Put
\[
 B_D(x,y,\mathbf j)=B_{D,0}(x,y)+\sum_{k=10}^{18}B_{D,k}(x,y,j_k).
\]
The products in \eqref{box} give degree at most two in each
physical mean. The polynomial is affine in $\mathbf j=(j_{10},\ldots,j_{18})$.
By Propositions~\ref{combine}, \ref{opening}, \ref{earlycharge}
and~\ref{latecharge} and the preceding averaging,
\begin{equation}\label{sumprice}
 \normc R\le\sum_i B_{D_i}(x_i,y_i,\mathbf j_i)
\end{equation}
for any valid choices with $(x_i,y_i)\in D_i$.

\subsection{Nine bounds for a single polynomial}
Map $D$ affinely onto $[0,1]^2$. Let $s,t$ be the local horizontal
and vertical coordinates, respectively. Put
\[
 \mathbf b(z)=((1-z)^2,\,2z(1-z),\,z^2)^{\mathrm T}.
\]
Write $b_{k,ri}(j)$ for the coefficient of
$\mathbf b_r(t)\mathbf b_i(s)$ in $B_{D,k}$, indexing from zero,
and $b_{0,ri}$ for the early part. We use the Bernstein product
rule as in \cite[Sec.~4.2]{D1}. With $L_0(z)=1-z,L_1(z)=z$,
\[
 L_i(z)L_j(z)=\mathbf b_{i+j}(z)/\binom{2}{i+j}.
\]
Thus in order $i+3r$ the tensor divisors are
$1,2,1,2,4,2,1,2,1$. An alternative is to compute the
coefficients from the exact polynomial values at $0,1/2,1$
along each axis,
\begin{equation}\label{bern}
 v_0,\qquad 2v_{1/2}-(v_0+v_1)/2,\qquad v_1 .
\end{equation}
Because of the negative weights in \eqref{bern}, we evaluate
the same rational polynomial at all three points. We recover
its coefficients before maximizing over overlaps.
Section~S4-A of the supplementary proofs gives the file order.

All feasible late overlaps lie in
\[
 [j_-,j_+]=[\max(0,x_l+y_l-1),\,\min(x_h,y_h)] .
\]
Set $\mathrm S=10^{13}$ and, at each position, compute
\begin{equation}\label{ceiling}
 U_D[r,i]=\left\lceil\frac{\mathrm S}{\normc}
 \left(b_{0,ri}+\sum_{k=10}^{18}
 \max_{j\in\{j_-,j_+\}} b_{k,ri}(j)\right)\right\rceil .
\end{equation}
Coefficient extraction, endpoint comparisons, normalization by
$\normc$ and the ceiling in \eqref{ceiling} are all exact.
Each late coefficient is affine in its own field's overlap. Thus for
every feasible $\mathbf j$, the normalized coefficient matrix
of $B_D/\normc$ is bounded entrywise by $U_D/\mathrm S$.
The maximizing overlaps can differ between positions. Since
all basis functions are nonnegative,
\begin{equation}\label{envelopeD}
 \frac{B_D(x,y,\mathbf j)}{\normc}
 \le\frac{\mathbf b(t)^{\mathrm T}U_D\mathbf b(s)}{\mathrm S}.
\end{equation}
Keeping all nine entries lets us exploit the relations among
the three weights on each axis.

\newcommand{\leafdata}{
\begin{table*}[!t]
\centering
\caption{Coefficient ceilings and row bounds at scale $10^{13}$}
\label{leafexamples}
\renewcommand{\arraystretch}{1.18}
\begin{tabular}{@{}lrrrrr@{}}
\toprule
Collection & $r$ & $U_D[r,0]$ & $U_D[r,1]$ & $U_D[r,2]$ & $m_r$\\
\midrule
E &0&10631334014677&10631549324996&10631734240425&10631734240425\\
 &1&10632905252977&10632762635830&10631650943358&10632905252977\\
 &2&10632032472173&10632736386923&10631526897700&10632291432635\\
\midrule
D &0&6721789160814&6718476806289&6714856323281&6721789160814\\
 &1&8168057424640&8460686584942&8672699286186&8672699286186\\
 &2&9615227017732&10204345376429&10632538945493&10632538945493\\
\bottomrule
\end{tabular}
\end{table*}
}
\narrowonly{\leafdata}
\section{The certificate and the product bound}\label{cert}
\subsection{Maximizing along one axis at a time}
Let $M(a,b,c)$ be the maximum on $[0,1]$ of
$a(1-z)^2+2bz(1-z)+cz^2$. Put $d=2b-a-c$. Then
\begin{equation}\label{quad}
 M(a,b,c)=
 \begin{cases}
 \max(a,c), & b\le\max(a,c),\\[2pt]
 a+(b-a)^2/d, & b>\max(a,c).
 \end{cases}
\end{equation}
In the first case the convex combination cannot exceed the
larger endpoint. In the second, $d>0$ and the concave
quadratic has vertex $(b-a)/d\in(0,1)$. Let $M_\uparrow=\lceil M\rceil$.
For the three rows of $U_D$ set
\begin{align*}
 m_r&=M_\uparrow(U_D[r,0],U_D[r,1],U_D[r,2]),\\
 H_D&=M_\uparrow(m_0,m_1,m_2).
\end{align*}
By nonnegativity of the outer weights,
\begin{equation}\label{axis}
 \mathbf b(t)^{\mathrm T}U_D\mathbf b(s)
 \le\sum_{r=0}^2\mathbf b_r(t)m_r\le H_D .
\end{equation}
Each univariate maximum is exact before rounding. Their
composition gives an upper bound since the rows may peak at
different $s$. Table~\ref{leafexamples} gives two examples.

\begin{lemma}[Computer-assisted coordinate bound]\label{numeric}
The triangle $0\le x\le y\le1$ admits a finite cover by closed
rectangles with the preceding choices. On each rectangle,
\[
 H_D\le\mathrm H=10632538945493 .
\]
\end{lemma}
\begin{IEEEproof}
Start with the unit square. Bisect a longest side, choosing $x$
on ties. In each path a zero selects the lower half and a one
the upper half. The $2395$ retained paths are distinct and
prefix-free. A traversal from the root verifies $x_l\ge y_h$
for every omitted subtree. The finitely many closed leaves thus cover $x<y$
and its closure in the square. A second check splits the $x$ axis
at all vertical edges. In each of the 460 closed strips $[l,r]$
the vertical intervals of the leaves spanning the strip cover
$[l,1]$, including the diagonal and all strip boundaries.

For each leaf use its opening estimate, early plane group and
potential collection. Compute $B_{D,0}$ as in Appendix~\ref{initial}.
For each late field and corner, read the replacement key and five
slopes. Recompute the two intercepts over the full grids using
\eqref{intercept} and its history counterpart. With the directed
bounds of Section~S3-C, form the rational polynomials in
\eqref{corner} and \eqref{box}. Compute \eqref{ceiling} at all
nine positions.

Of the $21{,}555$ entries, 21 on 13 leaves exceed $\mathrm H$.
The largest is $10632925765322$. On each leaf apply \eqref{quad}
to the three rows and then to the three rounded row bounds. If $b>\max(a,c)$, use arbitrary-precision integers
to compute \mbox{$a+\lfloor((b-a)^2+d-1)/d\rfloor$}. Otherwise
use $\max(a,c)$. Among the $2395$ values of $H_D$, the maximum
$\mathrm H$ occurs only on the D leaf in Table~\ref{leafexamples}.
\end{IEEEproof}

\begin{IEEEproof}[Proof of Theorem~\ref{main}]
Choose a leaf for the ordered physical means of each site.
By \eqref{sumprice}, \eqref{envelopeD}, \eqref{axis} and
Lemma~\ref{numeric},
\[
 R\le\sum_i H_{D_i}/\mathrm S\le n\mathrm H/\mathrm S=\beta_* n .
\]
Exponentiating gives \eqref{result}.

For the strict comparison put $u=2241/102241$ and $v=1/3$.
The identity $2\atanh z=\ln((1+z)/(1-z))$ gives
$\log(2.08964)=1+\atanh(u)/\atanh(v)$.
Integrating the geometric series gives
$\atanh z=\sum_{j\ge0}z^{2j+1}/(2j+1)$ for $0\le z<1$.
Keep two numerator terms and bound the denominator tail by
a geometric series starting at $v^{11}/11$. This gives
\begin{align*}
 \log(2.08964)
 &>1+\frac{u+u^3/3}
 {\displaystyle\sum_{j=0}^4 v^{2j+1}/(2j+1)+v^{11}/[11(1-v^2)]}\\
 &=\frac{214878249394623517478339}{202094857694864449041059}
 >\beta_* ,
\end{align*}
where the last inequality follows by cross multiplication.
Raising $2^{\beta_*}<2.08964$ to a positive power preserves
strictness. Section~\ref{pre} covers empty families and $n=0$.
\end{IEEEproof}

\wideonly{\leafdata}
\subsection{Two leaves of the certificate}\label{examples}
In Table~\ref{leafexamples} the column indices run from left
to right. Rows $r=0$ and $r=2$ correspond to the bottom and
top edges of each rectangle, respectively.

Path \code{00011111100010} gives the E leaf
$[29/128,15/64]\times[7/16,57/128]$. It uses the two-mean opening and the early plane group with ID 340. At the lower
left corner, the field-ten replacement has key 104 and
\mbox{$(\sigma,\zeta)=(0.67,0.08)$}. The stored overlap
$15499/102400$ rounds to $j_{\rm ref}=155/1024$. Shifting yields
$j_0=3031/25600$, already in the clipping interval.
The first two rows attain their maxima at endpoints. In the last row and
then on the vertical axis we obtain
\begin{align*}
 m_2&=10632032472173+\left\lceil\frac{703914750^2}{1913403973}\right\rceil,\\
 H_D&=10631734240425+\left\lceil\frac{1171012552^2}{1784832894}\right\rceil\\
 &=10632502531060<\mathrm H.
\end{align*}
This is the second largest $H_D$ in this order.

At the lower left corner use $\Psi_0$ of Section~\ref{transport} for the
field-ten posterior estimate. Keep both projection tests, all
history planes and the other fields fixed. Section~S5-A gives
a recovering pair for which the resulting normalized estimate
at the site exceeds $1.06359$ even before rounding the posterior
states. Thus this particular strategy needs the reverse comparison
to meet the target.

The D leaf on path \code{11011111010101010} uses the uniform
opening and the early plane group with ID 380. Its rectangle is
$[11/16,353/512]\times[255/256,1]$. The last row gives
$H_D=\mathrm H$. At the upper right corner $(353/512,1)$
both basis vectors select their last entry, so the fixed
upper envelope attains $\mathrm H/\mathrm S$ there (see \mbox{S4-B}).

\subsection{Reproducing the calculation}
Sections~S1--S4 of the \emph{Supplementary Proofs} give the
details of Lemma~\ref{numeric}. Section~S1 covers the opening
and early costs, S3-B checks Lemma~\ref{finitepairs}, and S2
and S3-C give grid bounds for \eqref{postprice}--\eqref{intercept}. Section~S4-B
derives two entries of Table~\ref{leafexamples} via \eqref{ceiling}.

Zenodo has reserved DOI
\mbox{\href{https://doi.org/10.5281/zenodo.25565643}{10.5281/zenodo.25565643}} for the verification
code and certificates. At the time of submission, the deposit
was awaiting public release.

For the full check in S4-C, install the dependencies in the
\emph{Reproducibility Package} and run
\mbox{\texttt{python -B verify.py}}. It checks the potential
pairs, 135 early planes and the cover, recomputes both intercepts
at 32,202 distinct corner records and compares all 21,555 entries
with the data. The search used a threshold of $1.0633$.
The proof bounds the polynomials using the recomputed entries.

An alternative check uses \eqref{interval} and recovers tensor
coefficients by \eqref{bern}. It shares inputs and some
elementary bounds and arrays with the primary check.
Section~S4-D checks \eqref{axis} directly from the stored
matrices. Reversing the axes, retaining rational maxima and
performing two rounds of Bernstein subdivision all give the
same global upper bound. These comparisons test only the
polynomial step.

\section{Conclusion}\label{conclusion}
A zero-error code can gain at most $0.0632538945493$ bits per
use over assigning disjoint coordinates to the senders.
The transport inequality separates two tasks. One family supplies
an optimal coupling of whole words. The other supplies conditional
bit tables whose joint law serves both the projection estimate
and the comparison with the reverse optimum. Exchanging the tasks
removes the two global optimization values. This part of the
converse applies to cancellative pairs. Full recovery connects
the residual entropies to the channel outputs in \eqref{balance}
and allows us to decode the crossed pair in Section~\ref{replace}.

Subdividing the fixed polynomial envelope cannot lower its
maximum at the D corner. There $y=1$ forces every $j_k=x=353/512$,
yet all nine late coefficients of $j_k$ are negative and the
calculation uses $j_-=175/256$. Thus even at the peak the
relaxation loses information. One possible improvement is to retain relations between
fields when bounding the overlaps. For example, the total expected
overlap cannot decrease with the field. Using this constraint
would require comparing sums over coordinates before maximizing
the overlap terms separately. Whether a zero-error code can exceed one bit per use remains open.

\let\ArticleSection\section
\let\ArticleSectionDisplay\thesectiondis
\appendices
\section{The opening and the early fields}\label{initial}
Here we derive the polynomial $B_{D,0}$ used in \eqref{sumprice}.
The supplementary proofs give the grid rules and arithmetic.

\subsection{Bounding the opening cost}
At a grid vertex $p,q$, use any feasible $11$ mass $z\ge pq$.
With $H_4$ the entropy of $(z,p-z,q-z,1-p-q+z)$,
\[
 \Sigma(p,q)\ge\max\{0,(z-pq)g_1+H_4-h(p)-h(q)\}.
\]
Separate concavity extends the lower bounds at four vertices by
bilinear interpolation. Bound the entropies in $G$ by their
midpoint codes. The resulting upper bound is bilinear, so it
suffices to check the corners. By exchange and simultaneous
complementation one need only cover $p\le q$, $p+q\le1$.
Quartering squares until this test succeeds proves
$G\le1.074$ on 49 terminal squares up to symmetry.

On 56 physical rectangles we also use the two means in
\eqref{mean}. Round the two independent probabilities separately
to a 177-knot axis, preserving means. Separate convexity of
$-\Sigma$ and the allowances in \eqref{chord} give an upper
price matrix. At knot means its expected value is bilinear
in the probability vectors. As in Lemma~\ref{fixed}, one can
reduce first one law and then the other to at most two points.
For each first support, taking the upper concave hull on the
second axis performs the latter maximization.

For interior means in a grid cell, any such supports remain
feasible at the cell's corners, allowing zero mass.
The weights vary affinely on each axis. Thus the bilinear
interpolant of the four upper bounds dominates every choice.
On a physical rectangle crossing several cells, interpolate
the four physical corner values and lift this surface by the
largest excess of the grid bound over it at the vertices of
all clipped cells. Bilinearity on each piece suffices. One may
also use a constant bound valid on the whole rectangle.
Substitute a single such surface for $M$ in \eqref{T}, using
affine upper codes for both entropies and one of these codes
for their minimum. This gives degree at most two in each variable.

\subsection{Common-zero planes}
Each of fifteen groups provides one plane per early field for
\eqref{earlyformula}. To prove domination, fix the two indicators
on a test square. For $0\le t<1$ the function in Section~\ref{early}
satisfies
\[
 (\ln2)p(1-p)\phi_t''(p)=t-(1-r)p/(1-rp).
\]
For $t>0$ it changes from convex to concave, and the intercept
of its tangent starts at zero with derivative $-p\phi_t''(p)$.
An interior tangent with nonnegative intercept therefore touches
the concave part and dominates the initial convex part by its
endpoint values. For $t=0$ concavity suffices. These tangents
also dominate $\Phi_t$. Bound the other entropies by affine
codes and evaluate $\Lambda$ at trial slopes. This gives a
bilinear upper bound for the selected test. If the proposed
plane dominates at the four corners, it works throughout.
Otherwise try another indicator pair or subdivide. The check
covers all 135 planes in 50,669 terminal squares up to symmetry.

Finally $j_k-xy=z_0-(1-x)(1-y)$. With $W=e_k r$ and $D'=A+2B$,
the early cost including its overlap term becomes
\begin{align*}
 &W[D'-B(x+y)]-b_k(1-x)(1-y)\\
 &\qquad+W h(\delta z_0)+z_0\big[b_k+e_k d((1-r)/f\Vert1/4)\\
 &\hspace{42mm}+W(-h(\delta)-\delta D'+C'/f)\big].
\end{align*}
Divide an upper bound for the bracket by $W\delta$ to obtain
$s$. The last two terms together are at most $W\ell(-s)$ by
\eqref{code}. Use a lower bound for $b_k$ in the negative term.
The nine fields now give a bilinear bound. Use a group minimizing
this bound at the midpoint throughout the rectangle and add the
opening bound with weight $\omega$ to obtain $B_{D,0}$.

\section{Bounding the history term}\label{latent}
At a knot fix $u,v,p$. In \eqref{historyprice}, both interior
information deductions depend on the common hidden mass $d\kappa$.
To separate them, use the nonnegative last cell in \eqref{table}.
For $0\le z\le M$ put
\[
 \Env(M,z,A,B)=\max_{0\le t\le1}
 \{tA+(1-t)B-M\mathcal J(z/M,t)\}.
\]
At $M=0$ this means $\max(A,B)$. For any real $D'$ and $E'\ge0$
define
\begin{align*}
 X_*&=d(D'-E')-(1-u)\lambda^K_1\narrowonly{\\ &\quad}
    +\Env(1-u,d,d(\bar s_1-D'),0),\\
 Y_*&=-dD'-(1-v)\lambda^K_2\narrowonly{\\ &\quad}
    +\Env(1-v,d,d(\bar s_2+D'-E'),0).
\end{align*}
Adding $dE'(1-\vartheta-\varphi+\kappa)$ to \eqref{fee} gives
the upper bound
\begin{equation}\label{envelope}
\begin{aligned}
 F_{\rm hist}\le{}&dE'+\Env(v,\beta_0,s_2\beta_0,X_*)\narrowonly{\\ &}
 +\Env(u,\alpha,s_1\alpha,Y_*).
\end{aligned}
\end{equation}
Indeed split the interior slopes into $\bar s_1-D'$ and
$\bar s_2+D'-E'$. The remaining interior amount is
$d[E'+(D'-E')\vartheta-D'\varphi]$. Maximize first over
$1-\kappa/\vartheta$ and $1-\kappa/\varphi$ separately in
$[0,1]$, omitting zero weights. This yields the two inner
envelopes. Maximizing over $1-\vartheta,1-\varphi$ gives
the outer ones. The envelope is at most $\max(A,B)$.
A second bound, from coding the gate given failure at any
probability $0<q<1$, is
\[
 \max\{A,B-z\log q\}-(M-z)\log(1-q)-Mh(z/M).
\]

The correction $\rho q_\sigma(P,Q)$ adds a constant, a multiple
of $k_1$ and a nonnegative multiple of $\vartheta^2$.
Use $\vartheta^2\le\vartheta$ to change the first multiplier
locally, leaving $\mathcal Q_i$ unchanged. For a sharper bound
use $\vartheta^2=\max_{0\le s\le1}(2s\vartheta-s^2)$ and
interpolate the supremum with its known quadratic term removed.
The supplementary proofs give the interpolation error and the
directed evaluation of both bounds.

\narrowonly{\newpage}
\section*{Acknowledgment}
The author used OpenAI Codex to help develop and check the
mathematical arguments in Sections~\ref{fields}--\ref{cert} and
the appendices, to write and test the verification software,
and to prepare the numerical certificate. Codex also assisted
with the literature review in Section~\ref{intro}, generated
Fig.~\ref{flow}, and drafted and edited text throughout the
article and the supplementary proofs.

\onecolumn
\let\section\ArticleSection
\let\thesectiondis\ArticleSectionDisplay
\setcounter{section}{0}
\setcounter{equation}{0}
\setcounter{table}{0}
\renewcommand{\thesection}{S\arabic{section}}
\renewcommand{\theequation}{S\arabic{equation}}
\renewcommand{\thetable}{S\arabic{table}}
\renewcommand{\theHsection}{supp.\arabic{section}}
\renewcommand{\theHequation}{supp.\arabic{equation}}
\renewcommand{\theHtable}{supp.\arabic{table}}
\setcounter{tocdepth}{2}
\pdfbookmark[0]{Supplementary Proofs}{supstart}
\begin{center}
{\LARGE Supplementary Proofs\par}
\end{center}
\large
\noindent
This supplement describes the finite inequalities used in
the proof of Theorem~\ref{main}. Sections~\ref{sup-initial}
and~\ref{sup-latent} give the constructions behind the two appendices.
Section~\ref{arithmetic} specifies the direction and precision
of the bounds. Section~\ref{replay} connects the calculations
to the data and verification programs. Section~\ref{comparison}
compares local costs and explains the interpolation threshold. Section, table and
equation numbers beginning with S refer to this supplement.
All other references and the notation follow the article.
Logarithms are binary unless written $\ln$.
\section{Computing the opening and early contributions}\label{sup-initial}
\subsection{A uniform opening estimate}
The opening price depends on the two means through $M(x,y)$
in \eqref{mean}. We first give a single bound valid for all means.
It suffices to show $G(p,q)\le1.074$ on the entire
unit square. At a vertex $(p,q)$ select a feasible joint mass $z$
at $11$ with $z\ge pq$. Then
\begin{equation}\label{gain}
 \Sigma(p,q)\ge
 \max\{0,(z-pq)g_1+H(z,p-z,q-z,1-p-q+z)-h(p)-h(q)\}.
\end{equation}
The four entries give the joint law. Use lower bounds on $g_1$
and the joint entropy and upper bounds on the two marginal entropies.
The optimum in the interior has odds ratio $f_1=11/4$,
as follows by differentiating with respect to $z$. This suggests
the smaller root of $7z^2-[4+7(p+q)]z+11pq=0$.
At scale $L=2^{40}$ let $i=Lp$, $j=Lq$ and $b=4L+7(i+j)$.
Use
\[
 Lz=\operatorname{clip}\left(\left\lfloor
 \frac{b-\floor{\sqrt{b^2-308ij}}}{14}\right\rfloor\right)
\]
with clipping interval $[\max(i+j-L,\ceil{ij/L}),\min(i,j)]$.
The proof uses only the checked cell masses and the sign of $z-pq$.

The maximum reward $\Sigma$ is separately concave. On any rectangle its bilinear
interpolant from the four lower bounds is therefore a lower bound
throughout. For the two entropies in $G$ take the codes of the
coordinate midpoints, rounded upwards at their endpoints.
Subtract the lower reward interpolant divided by $\gamma$.
This bilinear upper bound attains its maximum at a corner.
Exchange of the two bits and simultaneous complementation preserve
$z-pq$ and information, so it suffices to cover
$p\le q$, $p+q\le1$. Starting with the whole square, discard
squares disjoint from this region and split both axes at their
midpoints whenever the test fails. With $f_1=11/4$ and
$\gamma=.03769$ the strict test against $1.074$ passes on 49
terminal squares of maximum depth five.

\subsection{Retaining both means}
For a second estimate, round $i^2/(2\cdot88^2)$, $0\le i\le88$,
to the nearest multiple of $2^{-17}$ and include the reflections
in $1/2$. These 177 knots are used for both the random
probabilities and their prescribed means. Round $\widehat p,\widehat q$ independently
to neighboring knots with their means preserved. Their law remains
a product. The negative of the reward is separately convex,
and \eqref{chord} controls the only losses, one for each entropy.
For a trial code, let $s$ be the secant slope through the lower
entropy bounds at consecutive knots. Round $2^{40}/(1+2^s)$
numerically to an integer in $[1,2^{40}-1]$ and divide by $2^{40}$.
Use the larger endpoint difference between the upper code and
the lower entropy. At each knot take the larger of the adjacent allowances. One can
then take the smaller of this value and its reflection since
the true chord deficit is unchanged under reflection. Use
\eqref{gain} at the knots, include the two allowances and round
the resulting upper entries upwards to multiples of $2^{-31}$.

Call this matrix $W$ and let $F(x,y)$ be the maximum of
$\E W$ over independent knot laws with means $x,y$. The preceding
rounding gives $M(x,y)\le F(x,y)$. For knot means we compute
upper bounds on $F$. The objective is bilinear in the probability vectors.
At a maximum one can first replace the first vector by a vertex of
its mean polytope without decreasing the value, and then the second
by a vertex. As in Lemma~\ref{fixed}, at most two masses are needed
on either axis. Enumerate a singleton at the first mean and every
strictly straddling pair $l<x<r$ with masses
$(r-x)/(r-l),(x-l)/(r-l)$. Round each resulting column price
upwards on the same scale. The largest possible expectation on the
second axis is the upper boundary of the convex hull of the pairs
(knot, price), since attainable means and costs are exactly their
convex combinations. Process knots in increasing order, deleting
a middle point whenever its two consecutive slopes are increasing
or equal. The chord between the outside points then dominates the
deleted one. When the slopes decrease throughout, the remaining
polygonal line is concave and dominates all points. Its segments
are attained by mixing their endpoints. Round its values upwards
and maximize over the first supports. The primary calculation
checks $W_{ij}=W_{ji}=W_{176-i,176-j}$ with indices from zero.
Swapping the laws or reflecting both preserves the objective
under the corresponding change of means. Thus the original and
symmetry-related bounds dominate the same $F$ at a given mean
pair. We may take their minimum there.

Between two consecutive knots on each mean axis, the two supports
for an interior pair of means remain feasible at every vertex,
allowing a zero mass. The weights vary affinely on each axis,
so the expectation for fixed supports is bilinear. Interpolating
the four upper values at knot means bounds this expectation and
hence the maximum. The same argument restricted to a line applies
if one mean is a knot. This proves the two-mean bound everywhere.

A physical rectangle may cross many mean cells. Evaluate the
piecewise bilinear surface at every intersection of the two
endpoint-augmented lists of internal grid lines. Let $H$ be
the maximum of these values, $L$ the bilinear surface through
the four physical corners, and $\delta$ the maximum excess over
$L$ at the intersections. The difference on each small piece is
bilinear. Thus both $H$ and $L+\delta$ bound the entire surface.
For a leaf requesting the two-mean estimate use $1.074$ if
$H\ge1.074$, otherwise $H$ if the raised surface reaches $1.074$,
and the raised surface in the remaining case. For other leaves
use $1.074$ throughout.

In \eqref{T} replace $h(x),h(y)$ by the upper codes at the
midpoints of the physical intervals. For the minimum use the
code whose midpoint is farther from $1/2$, choosing the second
on ties. Either code dominates the minimum on the whole box.
The four multipliers are nonnegative. Multiplying the chosen
opening surface by $(1-x)(1-y)$ and using the other three terms
therefore gives a polynomial upper bound of bidegree at most $(2,2)$.

\subsection{The 135 common-zero planes}
For the common-zero function $\phi_t$ in Section~\ref{early} with retention
$r$, direct differentiation gives
\[
 (\ln2)p(1-p)\phi_t''(p)=t-\frac{(1-r)p}{1-rp}.
\]
Here $0\le t<1$. For $t=0$ the function is concave. For $t>0$
it is first convex and then concave. The tangent intercept
$\phi_t(p)-p\phi_t'(p)$ tends to zero as $p\downarrow0$ and
has derivative $-p\phi_t''(p)$. Thus an interior tangent with
nonnegative intercept touches the concave part. It lies above the
curve there and also on the initial convex segment by checking the
two ends of that segment. It is an affine majorant of the least
concave majorant $\Phi_t$ as well.

Set $a_0=-\log(1-p)$, $a_1=-\log p$ and define
$b_0,b_1$ similarly at $rp$. The tangent has endpoint values
\[
 (1-t)a_0-b_0/r,\qquad
 (1-t)a_1-(1/r-1)b_0-b_1.
\]
The first must have a certified nonnegative \emph{lower} bound.
For pricing, upper-bound both endpoint values. The primary
calculation takes $p$ equal to the larger of the relevant
midpoint and $2t/(1-r)$, checking $0<p<1$ and the intercept.
For $\Lambda(c,d)$ with $\lambda_0=1/3$ take any rational $z>0$
and substitute $s=-\log z$ to get
\[
 \Lambda(c,d)\le c\log(1+z)+(d/3)\log(1+z^{-3}).
\]
Throughout the square $c,d\ge0$. The checker proposes $z$
with denominator~$2^{22}$.

On a test square fix the indicators $\xi,\psi$. Apply the
tangent bounds above to both $\Phi$ terms of \eqref{second},
the affine codes at $r u_0v_0,u_0v_0$ to $h(ruv),h(uv)$,
where $u_0,v_0$ are the coordinate midpoints,
and an upper value to $h(r)$. The resulting expression is
bilinear in $u,v$. Round its coefficients in the basis $1,u,v,uv$
upwards and those of the proposed plane downwards in units of
$10^{-15}$. This direction is valid even for signed coefficients
because all basis functions are nonnegative. A nonpositive
difference at the four vertices proves the inequality for the
whole square. It suffices that one pair of indicators works on
that square. If none does, quarter the square and repeat.
For $\eta=0$ one pair suffices. The function and the plane are
symmetric under exchange of $u,v$ with the indicators exchanged.

There are fifteen lists of nine triples $(A,B,C')$ in
\eqref{earlyformula}, stored with denominator $10^{10}$.
All 135 planes pass on 50,669 terminal squares up to symmetry.
A separate calculation using natural logarithms and an alternating
bisection order checks 71,459 terminal rectangles without symmetry.

\subsection{Eliminating the early overlaps}
In a fixed list and field let $W_e=e_k r$, $D'=A+2B$,
$z_0=1-x-y+j_k$ and $\delta=1-1/f$. Since
$j_k-xy=z_0-(1-x)(1-y)$, \eqref{earlyformula} gives
\begin{align*}
 C_{ki}+b_k(j_k-xy)={}&W_e[D'-B(x+y)]-b_k(1-x)(1-y)
                    +W_e h(\delta z_0)\\
 &+z_0\big[b_k+e_k d((1-r)/f\Vert1/4)
              +W_e(-h(\delta)-\delta D'+C'/f)\big].
\end{align*}
Use an upper bound for the bracket and divide it by $W_e\delta>0$
to obtain $s$. With $z=\delta z_0$ the remaining entropy term
divided by $W_e$ is at most $h(z)+sz$. For any $0<q<1$,
\[
 h(z)+sz\le\max\{-\log(1-q),-\log q+s\}.
\]
This follows by taking the larger endpoint of the affine code.
The calculation uses an interior $q$ on the $2^{-15}$ grid,
which gives an upper bound for $\ell(-s)$.
A lower enclosure of $b_k$ is used in $-b_k(1-x)(1-y)$.
Summing over the nine fields leaves an expression of the form
$A'+B'(x+y)+C''(1-x)(1-y)$. Choose a list minimizing this bound
at the physical midpoint and use it throughout the rectangle.
Adding the upper bound for $\omega T$ above produces $B_{D,0}$.

\section{The history supremum at a knot}\label{sup-latent}
\subsection{Eliminating the three hidden probabilities}
We bound the supremum in \eqref{historyprice} in two steps.
We first separate the interior cells of \eqref{table} and
then account for the correlation correction. For $0\le z\le M$ set
\[
 \Env(M,z,A,B)=\max_{0\le t\le1}
       \{tA+(1-t)B-M\mathcal J(z/M,t)\}.
\]
At $M=0$ the last term is zero, so the envelope is $\max(A,B)$.
An outer envelope may therefore be positive even at zero mass.
For example, set $u=v=p=D'=E'=0$ and $\lambda^K_1=-1$
with all code slopes and $\lambda^K_2$ zero. The quantities
below give $X_*=1$, so the first outer envelope is
$\Env(0,0,0,1)=1$.
The envelope is nondecreasing
in both price arguments. For fixed $u,v,p$, take any real $D'$
and any $E'\ge0$. Put
\begin{align*}
 X_*&=d(D'-E')-(1-u)\lambda^K_1+
                  \Env(1-u,d,d(\bar s_1-D'),0),\\
 Y_*&=-dD'-(1-v)\lambda^K_2+
                  \Env(1-v,d,d(\bar s_2+D'-E'),0).
\end{align*}
We claim
\begin{equation}\label{sup-envelope}
 F_{\rm hist}\le dE'+\Env(v,\beta_0,s_2\beta_0,X_*)
                         +\Env(u,\alpha,s_1\alpha,Y_*).
\end{equation}
To verify it add the nonnegative quantity
$dE'(1-\vartheta-\varphi+\kappa)$ from the last cell.
The two interior slope terms and this quantity sum to
\begin{align*}
 &d(\bar s_1-D')(\vartheta-\kappa)
       +d(\bar s_2+D'-E')(\varphi-\kappa)\\
 &\hspace{15mm}+d[E'+(D'-E')\vartheta-D'\varphi].
\end{align*}
In the first term factor out $\vartheta$ and maximize over
$1-\kappa/\vartheta$ with the corresponding information deduction.
In the second factor out $\varphi$ and maximize over
$1-\kappa/\varphi$. Treating these ratios as free numbers in
$[0,1]$ enlarges the admissible set. Zero factors contribute zero.
After including the $k_1,k_2$ terms this gives
$\vartheta X_*+\varphi Y_*+dE'$. The two exterior terms and
deductions remain. Maximizing them with their associated terms
in $1-\vartheta,1-\varphi$ gives \eqref{sup-envelope}.
The exterior event in direction two involves $1-\vartheta$.
Its contribution pairs with $X_*$ to give
\[
 (1-\vartheta)s_2\beta_0+\vartheta X_*
         -v\mathcal J(\beta_0/v,1-\vartheta).
\]
The event in direction one involves $1-\varphi$ and is paired with
$Y_*$.
The multipliers may differ between knots.

For $0<q<1$, two upper bounds for the envelope are
\begin{equation}\label{gate}
\begin{aligned}
 \Env(M,z,A,B)&\le\max(A,B),\\
 \Env(M,z,A,B)&\le\max\{A,B-z\log q\}
              -(M-z)\log(1-q)-Mh(z/M).
\end{aligned}
\end{equation}
The first uses $\mathcal J\ge0$. For the other, let a gate of
probability $z/M$ permit success with probability $t$.
Computing information as a reduction of gate entropy gives
\[
 M\mathcal J(z/M,t)=Mh(z/M)
       -(M-zt)h\left(\frac{z(1-t)}{M-zt}\right).
\]
Apply the upper code with reference $q$ to the last entropy.
The resulting expression in $t$ is affine. Its two endpoints
give \eqref{gate}. A vanishing prefactor makes its entropy term zero, including
when $M=zt$. For $z=0$ the first bound is exact, even at $M=0$. This derivation explains why a \emph{lower} chord for
$h(z/M)$ is needed in the second bound.

\subsection{The quadratic correction}
With $k_1=(1-u)\vartheta$, expansion gives
\begin{align*}
 \rho q_\sigma(P,Q)&=C_0+C_1' k_1+C_2'\vartheta^2,\\
 C_0&=\rho q_\sigma(U_0u,V_0v),\quad
 C_1'=2\rho\zeta(\sigma U_0u+V_0v),\quad
 C_2'=\rho\sigma\zeta^2(1-u)^2 .
\end{align*}
A linear upper bound follows from $\vartheta^2\le\vartheta$.
In \eqref{sup-envelope} decrease $\lambda^K_1$ by
$C_1'+\rho\sigma\zeta^2(1-u)$ and add $C_0$ outside.
This substitution is local to the history calculation.
In particular the physical compensation in $\mathcal Q_i$ uses the
original multiplier.

For the quadratic bound use
$\vartheta^2=\max_{0\le s\le1}(2s\vartheta-s^2)$.
For fixed $s$ decrease $\lambda^K_1$ by
$C_1'+2s\rho\sigma\zeta^2(1-u)$ and add $C_0-C_2's^2$.
Taking the supremum over the latent table and $s$ in either
order gives the same supremum over their product. Let $f(s)$
denote the exact supremum over the table at fixed $s$.
Then $f(s)+C_2's^2$ is convex as a supremum of affine functions.
Use \eqref{sup-envelope} at $s=i/4$, $0\le i\le4$. If adjacent
upper bounds for $f$ are $A,B$, then at relative position $t$
the upper bound is
\[
 (1-t)A+tB+Ht(1-t),\qquad H=C_2'/16 .
\]
Its maximum is
$\max(A,B)+(H-|A-B|)_+^2/(4H)$, with zero correction at $H=0$,
by locating the vertex of the parabola. This expression is
nondecreasing in $H$ since the displayed function is so at
every $t$. Round $H$ upwards. The two dual multipliers in
\eqref{sup-envelope} may differ at adjacent values of $s$, since
convexity is used on the exact supremum before bounding its endpoints.
Take the largest of the four segment bounds. The linear and
quadratic bounds may be minimized at a knot when they use the same
feasible $p$. Both estimates then apply to the same coupling.

\section{Directed arithmetic for the finite inequalities}\label{arithmetic}
\subsection{Logarithms, entropies and codes}
A verification program needs one-sided bounds. We describe how
to obtain them with rational arithmetic, including at zero
probabilities. For a positive rational $z$ write $z=2^a v$, $1\le v\le2$, and put
$u=(v-1)/(v+1)$. The geometric series argument used in the main
proof gives
\begin{equation}\label{logseries}
 0\le \ln v-2\sum_{i=0}^{m-1}\frac{u^{2i+1}}{2i+1}
 \le \frac{2u^{2m+1}}{(2m+1)(1-u^2)} .
\end{equation}
Here $u\le1/3$ and $v=2$ gives $\ln2$. Add $a\ln2$ with the
appropriate sign, or take $a+\ln v/\ln2$ using the upper denominator
for a lower nonnegative quotient and conversely. For a signed
interval take the extremal endpoint quotients. In entropy terms
with zero mass omit the logarithm. The following choices give the precision used in the supplied
checks.

\begin{itemize}
\item The opening calculation floors each of 20 complete summands
in units of $2^{-50}$ and adds 21 units for an upper bound.
The tail in \eqref{logseries} costs less than one unit.
\item The first check of the early planes uses 32 terms and unit $2^{-94}$.
Starting with a downward value of $u$, multiply successively by it,
rounding products down. The first power has error below one unit.
If the error after power $k$ is at most two units, the next
error in these units is below $2/3+3^{-k}+1\le2$. Each odd power
divided by its index $k$ and floored has error below $1+2/k$,
with the first error below one. Multiplication of the sum by two
and the tail together require fewer than 130 units.
The second plane calculation divides a mantissa above $3/2$
by $3/2$ and adds $\ln(3/2)$ back. It uses
$\ln 2=\ln(3/2)+\ln(4/3)$. For each logarithm with argument in
$[1,3/2]$ we have $u\le1/5$. Flooring 15 complete
summands at scale $10^{20}$ and allowing one further unit for
the tail gives a width of 16 units. The widths add when these
intervals are combined, with the absolute multiplier for each term.
\item For rational probabilities a second procedure bounds
$\log(1/p)$ directly. Normalize $1/p$ to an exponent and a
mantissa in $[1,2]$, rounded separately down and up in units of
$2^{-96}$. In each branch square the mantissa, rounding in its
own direction, remove a factor two if necessary and update
the exponent by doubling and adding the carry. Each branch still
bounds the corresponding power of $1/p$ by monotonicity.
After 40 steps the logarithm of the remaining mantissa lies in
$[0,1]$. Divide the lower exponent and the upper exponent plus
one by $2^{40}$ to enclose the required logarithm.
\item The late field logarithms for the overlap coefficients and
entropy routines also use eight terms of \eqref{logseries} with
the looser tail $2u^{17}/(1-u^2)$ and outward rounding of natural
logarithms in units of $2^{-28}$. A lower bound on $F_f$ is
obtained from lower values on the $1/4096$ mesh by chords.
The formula $F_f(z)=(1+v)\log(1+v)-v\log v$, $v=(f-1)z$,
permits direct signed enclosure.
\end{itemize}

Set $G_0=2^{15}$. For an upper bound on $\ell(s)$ take an interior
trial probability
$q$ on the $1/G_0$ grid and use
$\max\{-\log(1-q),-\log q-s\}$ by \eqref{code}.
For $h_s(a)$ use this same bound, or an upper bound for
$h(a)-sa$ when $h'(a)=\log((1-a)/a)\ge s$ is verified by a
lower bound on the derivative. At $a=0$ use zero, and at $a=1$
use the unrestricted code. For a lower bound on $h(z/M)$ in
\eqref{gate} use chords through lower entropies at multiples
of $1/G_0$. This is valid by concavity also on the two end intervals.
Use opposite endpoints for coefficients of opposite signs.
In particular, both the entropy of the marking coin
and the entropy drop in \eqref{finefee} use upper bounds, while
$M_f$ in \eqref{postprice} uses a lower bound.

\subsection{The bounded-integer check of the potentials}
Put $K_0=2^{27}$. In this paragraph a unit means $1/K_0$.
Check that the potential entries have magnitude at most two.
Enclose each component of $m$ in \eqref{moment} by rounding down
and up in these units. Its magnitude
is at most one, including $1-1/\tau$ at $\Mark$ since $\tau\ge2/3$.
Use the upper endpoint in a dot product for a nonnegative
coefficient and the lower endpoint for a negative one.
These comparisons are made in units of $1/K_0^2$.

For \eqref{trial} form $H_X^-,H_Y^-$ by summing
$\floor{K_0\lambda h^-(z)}/K_0$ at the two relevant knots $z$,
where $h^-$ is a lower bound on entropy. The sums bound
$\lambda H_X,\lambda H_Y$ below. Accept only nonnegative
integer proposals for the trial prices and line slopes in units
of $1/K_0$, bounded by $2K_0$ in integer form. Cap the two prices
at $H_X^-,H_Y^-$ respectively. Use
\[
 c=\floor{2\lambda K_0/.693148}/K_0 .
\]
Nine terms and the geometric tail at $1/3$ give
$\ln2<.693148$, and $K_0/2\le K_0c\le2K_0$ is checked.
In \eqref{discount} take the floors of lower enclosures of
$h(a)/2$ and $h(a')/2$ at this scale. Compare the knots with
$1-t$ exactly.
Reduce these coefficients in the cut objective \eqref{cutdefs} before
forming the scalar majorant. Since $L_Y,L'_Y\ge0$, this step
weakens the deductions even when a coefficient in a later line
changes sign.

The following rules specify the directed calculation for the
$Y$ discount. Interchange the two families for $X$.
\begin{enumerate}
\item Use downward $p,q$ to form a downward product $pq$ in
the first term in \eqref{discount}. The subtracted maximum is
bounded upwards. Use the true order of the knots to order the jumps.
\item At each of the two jumps belonging to $q$ round the slope
increments $A(1-t),At$ down. For the increments of the value at
$\delta$ use
\[
 [A(1-t)]_{\rm down}(p^+-1)+Aq^+,\qquad
 [At]_{\rm down}(p^+-1),
\]
rounding up after summation, where $p^+,q^+$ are upward knots. These are upper
bounds because $p^+-1\le0$. Do the same for $p$ with the primed
coefficient. The central jump has exact slope $r$ and uses
$r(p^++q^+-1)$ rounded upwards.
\item Accumulate the slope lower bounds. At any line the true
slope lies between this sum and the sum plus four units. Use the
larger distance from $b_*$ to these endpoints in the square in
\eqref{discount}, divide by $4c$ rounding up, and add the
upper value at $\delta$. Include the initial zero line.
Round the resulting discount down, with zero as an alternative.
\item In \eqref{trial} replace the two entropy baselines by their
lower values. Both minima are nonnegative because the prices
have been capped. Use downward $C_X,C_Y$ from upward knots.
Divide by two and round the resulting lower bound on $S$ down.
If its numerator is $s^-$, compare the sum of the two upper dot
product numerators to $2K_0s^-$. Require the former to be at most
the latter at every pair.
\end{enumerate}

The slopes of all the lines are at most two because $A+A'\le1$
and $r\le1$. Their squared integer distances are at most
$(2K_0+4)^2$. Products with the denominator of $t$ are at most
$10^9 K_0<2^{60}$, and each intercept increment uses products
of at most $K_0$ by $K_0$ before division. There are at most five value increments of magnitude at most
$K_0+1$ in integer units. The divided square in any one line
is at most $(2K_0+4)^2/(2K_0)+1$ since $c\ge1/2$.
The sum of these bounds is below $16K_0$. Each dot product numerator
has magnitude at most $8K_0^2$. With the lower saving term included
a bound of $24K_0^2<2^{63}$ suffices. The integer arrays therefore
fit signed 64-bit arithmetic.

The second calculation of the saving uses arbitrary-precision integers
and the interval formula \eqref{interval}. It clears the knot
denominators by $P$ and those of $t,\lambda$ by $W$. With
$U=2^{44}W$ write the slopes as $\sigma_i/U$, intercepts as
$\eta_i/(UP)$ and the lower quadratic coefficient as $\Gamma/U$.
Specifically, use 23 terms of \eqref{logseries} to form lower
entropies $h^-$ and an upper value $(\ln2)^+$. Use
$\floor{2^{44}h^-(a)/2}/2^{44}$ for the half-entropy, and
$\Gamma=\floor{2U\lambda/(\ln2)^+}$.
For distinct slopes set $h_0=(\sigma_i-\sigma_j)^2$. In units of
$1/(UP^2)$ the pairwise upper bound~is
\[
 P\max(\eta_i,\eta_j)+
 \ceil{\frac{[Ph_0-4\Gamma|\eta_i-\eta_j|]_+^2}{16\Gamma h_0}}.
\]
This follows by substitution in \eqref{interval}. With the
single-line levels included, subtract the maximum from the
downward product term on the same scale. Clip the discount below
at zero and round down in units of $1/U$. Let $X^-,Y^-$ be the
lower entropy baselines $\lambda H_X,\lambda H_Y$ obtained with
the same half-entropies. Starting at $r_X=X^-$, take
\[
 d_Y=\min\{Y^-,d_Y^-(r_X)\},\quad r_Y=Y^--d_Y,\qquad
 d_X=\min\{X^-,d_X^-(r_Y)\},
\]
where $d_Y^-,d_X^-$ are the rounded discounts. The two minima in
\eqref{trial} now give $d_Y$ and $\min(X^--r_X,d_X)$ as lower
bounds. Use $X^--d_X$ for the next trial $r_X$ and retain the
best lower bound over at most twelve rounds, stopping early
if $r_X$ is unchanged. Each trial is valid
on its own. If a cut mean is zero or one, the routine may use
zero for that discount. It can also use zero saving directly
when both $C_X,C_Y$ vanish. The final comparison uses exact
moments and cross multiplication at every state pair.

\subsection{Interpolation and the two node arrays}
We give further details of the conversion to units of $1/S_0$
with $S_0=2^{23}$. In \eqref{chord} bound the endpoint excess
by an upper code minus a lower entropy. For the fine axis round
up at scale $2^{40}$ and take the maximum over incident intervals.
All knot allowances are at most $1/128^2$. For an upper bound on
$\delta_h$ take $h^+(l)-h^-(r)$ or zero, whichever is larger.
For $J(l,r)$ use
\[
 -(1-l)\log(1-l)+(1-r)\log(1-r)+1.443(r-l)
\]
with outward signs. Six positive terms of the series for $\ln2$
give $1.443\ln2>1$.

For coarse interpolation the upper-knot weight is rounded down
to a multiple of $1/K_0$. With potential entries in $[-2,2]$
this costs at most $4/K_0$ in absolute value, plus at most $1/K_0$
for flooring the interpolated value itself. A second interpolation
takes a convex combination of the first errors. The total per
component is at most $10/K_0$. Since only three entries of
$\bar m$ are nonzero or potentially nonzero, each of magnitude
at most one, add $30w_k/K_0$ to \eqref{postprice}. Use the
exact rational row for $\Mark$.

For example, if $z_0,z_1,z_2$ are the first three rounded components,
group the unmarked cost excluding $U_{\rm rep}$ as
$d_0+xd_x+yd_y+(1-y)D(a,b)+(1-x)D(b,a)$ with
\begin{align*}
 d_0={}&-w_k(z_0-.26z_1-.45z_2)-\theta_k M_f/2\\
       &+\nu_k(\epsilon_a+\epsilon_b)/4+w_k(e_{\rm fine}+30/K_0),\\
 d_x={}&-w_k z_1+w_k aT_c(b),\qquad d_y=-w_k z_2+w_k bT_c(a),\\
 D(a,b)={}&h(a)\big[(w_k(1-b)-\theta_k)_+/2+p_k(1-b)\big].
\end{align*}
Round each signed contribution upwards since its outside multiplier
is nonnegative. For a signed numerator $m$ and positive denominator
$d$ use $\ceil{m/d}=-\floor{-m/d}$. For nonnegative factors one
may first round each factor upwards. The fine-grid allowances
use upper weights $\nu_k/4,o_k/2$ for the posterior and history
respectively. Integer products for the two potential interpolations
are bounded by $4K_0^2$, and for these allowances by
$2S_0\,2^{40}/128^2$, both below $2^{62}$.

The replacement data specify a cap $\sigma$, a value $\zeta$ and,
in order,
\[
 (s_1,s_2,s_1^K,s_1^{\rm opp},s_2^K,s_2^{\rm opp},
   \lambda^K_1,\lambda^K_2,\rho,j_{\rm ref}) .
\]
Round these ten quantities to the nearest multiples of $1/8192$,
breaking ties in favor of the even numerator.
The first eight have magnitude at most 16, $0\le\rho\le40$,
$0\le j_{\rm ref}\le1$. For \eqref{correction}, clip
\mbox{$j_{\rm ref}+(x_c+y_c)/2-.365$} to the feasible overlap
interval at the corner to obtain $j_0$.
The six pairs $(\sigma,\zeta)$ in the calculation are
\[
 (1,0),\ (.67,.08),\ (.75,.05),\ (.70,.08),\ (.60,.10),\ (.71,.08).
\]
At $u=i/G_0,v=j/G_0$ put $m=i(G_0-i)j(G_0-j)$.
Check that a trial square root is finite and in $[0,G_0^2/4]$.
After rounding and at most a unit adjustment, verify
$r^2\le m<(r+1)^2$ in integers. The test is safe because
$(G_0^2/4+1)^2<2^{63}$. Take $G_0^2p$
to be the minimum of $iG_0,jG_0,ij+\floor{\sigma r}$.
For $\sigma=1$ one can take $p=\min(u,v)$ directly, since for
$u\le v$, $u(1-v)\le v(1-u)$ implies the squared cap inequality.
In either case the table satisfies \eqref{cap}.

In Section~\ref{sup-latent}, proposals $D',E'$ are quantized in
units of $1/S_0$, with $|D'|\le64$, $0\le E'\le64$. The envelope
uses masses in units of $1/G_0^2$ and prices in units of
$1/(S_0G_0^2)$. If the mass numerator $M'$ is zero, return
$\max(A,B)$ directly. For $M'>0$ and submass numerator $z'$,
the integer lower bound from the entropy chord is
\[
 M'H_j+(G_0 z'-M'j)(H_{j+1}-H_j),\qquad
 j=\min(G_0-1,\floor{G_0 z'/M'}),
\]
where $H_j$ is a lower numerator for $h(j/G_0)$ at scale $S_0$.
Subtract the chord bound from the upper code expression
in \eqref{gate} and take the smaller of the two upper bounds.
If $z'=M'>0$, the chord selects the final knot and contributes zero.
Both the ordinary and the clipped
exterior constants in \eqref{urep} use upward prices. Among the
216 replacement rows, 112 use the linear estimate alone and 104
take the smaller of the linear and quadratic estimates for the
same table.

The integer numerators for the history terms have scale
$S_0G_0^2=2^{53}$. In real units the adjusted $X_*,Y_*$ in
\eqref{sup-envelope} have magnitudes at most 293 and 225, respectively.
The first multiplier changes by at most 68, the two adjusted
interior slopes have magnitudes at most 80 and 144, and each
information term costs at most one.
The sums are bounded by $128+16+68+80+1$ and $64+16+144+1$.
Each envelope uses the smaller of the two bounds in \eqref{gate}.
Its value lies between $\max(A,B)-1$ and $\max(A,B)$ for
$M\le1$. The sum of the two outer terms and $dE'$ thus has
magnitude at most $294+226+64<700$.
An intermediate code evaluation adds at most 16 in length and
one in entropy, since the code grid has denominator $2^{15}$.
The fixed quadratic contribution is at most 79 in real units.
After rescaling, the square for the chord remainder is at most
$(15S_0)^2$, with a possible addition below $60S_0$ for a
ceiling division. The bound $900S_0G_0^2<2^{63}$
suffices before the final weighted products, which are checked
separately. In the opening hull, prices have magnitude at most
$8\cdot2^{31}$ in integer units, and the interpolation and slope
comparisons fit within $128\cdot2^{17}2^{31}<2^{62}$.

Finally the two node arrays have magnitudes at most $128S_0$
in integer units and the proposed slope numerators at most $9S_0$.
Thus $(128+3\cdot9)S_0G_0^2<2^{62}$ bounds the absolute
intermediate sums for \eqref{intercept}. For each late field
enclose $b_k$ by applying the logarithm bounds to the signed
linear combination in Proposition~\ref{combine}. Round the midpoint
to a multiple of $10^{-6}$ for $\widetilde b_k$ and use the
larger distance to the interval ends for $\delta_k$ in \eqref{box}.
Use upper code lengths in $\mathcal Q_i$ and an upper value for $h(\tau)$
in \eqref{corner}. The multipliers $x,y,j$ of these lengths and
entropies are nonnegative. This fixes a rational polynomial before the Bernstein conversion.
The subsequent polynomial operations and final ceilings use
arbitrary-precision integers. This distinction matters in
\eqref{quad}. In the horizontal-first evaluation of the supplied
matrices, 1345 squares $(b-a)^2$ exceed $2^{63}-1$. The largest
requires 85 bits.

\section{Reproducing the numerical bounds}\label{replay}
\subsection{Inputs and checks}
The entry point for the \emph{Reproducibility Package}
(reserved Zenodo DOI \mbox{\href{https://doi.org/10.5281/zenodo.25565643}{10.5281/zenodo.25565643}})
is \code{verify.py}. The directory \code{check} contains all nine
inputs. The manifest fixes their versions. In
\code{transport_checked_c_dec23.json} and its counterparts for
D and E (replace \code{_c_} by \code{_d_} or \code{_e_}), the first
nine parameter integers give the $m_k$ of
Table~\ref{earlyparams}. The remaining blocks encode
$10^9(w_k,0,\theta_k,p_k,\nu_k)$ from Table~\ref{lateparams}.
The three files share these weights and all knots, with separate
potential vectors. At each field, use indices $23i+j$ for
the ordinary knot pairs, starting at zero. Index 528 has both
means equal to one and index 529 denotes $\Mark$.

In \code{rectangle_prices_dec12.json}, the 135 early planes
form fifteen groups of nine. The E and D examples use groups
with identifiers 340 and 380, respectively.
For replacement use \code{extended_prices_dec9q.json}, replacing
keys 88, 96, 104 and 112 by the corresponding entries of
\code{extended_options_dec9q.json}. Each of the 24 keys gives
nine rows. The tree \code{transport_tree_cde_dec23.json} stores
a path, a maximum coefficient ceiling, an opening flag and a
collection index per leaf. Use indices $0,1,2$ for C, D, E.
A corner key consists of two rational coordinates, $k-10$ and
the collection index. The value gives the replacement key and
the five slope numerators in the order $B,C,F,V,P$ of
\eqref{planes}. The $2395\cdot9\cdot4=86{,}220$ lookups
use 32,202 distinct keys. Recompute the intercepts even when
the slopes are supplied.

The last two files are \code{late-replay-cde-dec23.json} and
the corresponding CSV file. Read position $i+3r$ in a flat
array as $U_D[r,i]$. Thus CSV column \code{b01_1e13} contains
$U_D[1,0]$. Comparing the entire arrays detects changes that
preserve all leaf maxima. The number $1.0633$ in the tree was a
search target for the largest coefficient. The proof uses
\eqref{ceiling} followed by \eqref{axis}.

\subsection{Two coefficients from their corner prices}
We follow the E and D leaves in Table~\ref{leafexamples}.
Write $c_0,c_1$ for the bottom and top corners on the left edge
of the E leaf. For one late field put
\[
 T_{ab}(j)=L_{c_a}(c_b,j)+K_{{\rm sq},c_a}Z_{*,c_a}(c_b)^2 ,
 \qquad a,b\in\{0,1\}.
\]
Here $L_c$ is the rational affine function obtained from
\eqref{corner} using the directed bounds of Section~S3-C. The first
subscript selects the strategy and the second selects the point
where it is evaluated. At field ten the two strategies use keys
104 and 112, respectively. At horizontal index zero only this
edge contributes. Multiplying the two linear weights on the edge
shows that its middle coefficient in \eqref{box} is
\[
 b_{k,10}(j)=\tfrac12[T_{01}(j)+T_{10}(j)]
 +\widetilde b_k\big(j-x_l(y_l+y_h)/2\big)+\delta_k .
\]
The subscript $10$ here is the index pair $(1,0)$. In particular,
the coefficient of $j$ is
$(\eta_{c_0}+\eta_{c_1})/2+\widetilde b_k$.
Maximize on $[0,15/64]$. Only fields 11, 14 and 15 use
the upper endpoint.

For the D leaf and position $(2,2)$ only the upper right corner
contributes. Its residual square vanishes. All nine coefficients
of $j$ are negative, so all fields use $j_-=175/256$. At the
physical corner itself $y=1$, which forces $j=x=353/512$.
At this corner alone, replacing $175/256$ by $353/512$ in
all nine terms and retaining the other estimates changes the
ceiling from $10632538945493$ to $6595160531121$. This explains
why the envelope can reach the bound even though the original
constraints leave slack there.

\begin{table}[!t]
\centering
\caption{Contributions to two coefficients after normalization,
rounded down at scale $10^{16}$}\label{floors}
\renewcommand{\arraystretch}{1.12}
\begin{tabular}{@{}lrr@{}}
\toprule
Contribution & E, $(1,0)$ & D, $(2,2)$\\
\midrule
Opening and fields 1--9 &2117603565662188&1491750096773480\\
10&1945271227644992&1679589980585680\\
11&1781780436619207&1563269377380634\\
12&951132639906692&1028265639877126\\
13&1101145784655993&1115516755301318\\
14&476758856539781&734418696622386\\
15&544634658996915&768784342612070\\
16&351311482782163&656770712427907\\
17&502043091566412&729270853567067\\
18&861223508602196&864902490344795\\
\midrule
Sum &10632905252976539&10632538945492463\\
\bottomrule
\end{tabular}
\end{table}

Table~\ref{floors} lists the ten terms inside the parentheses in
\eqref{ceiling}, each divided by $\normc$, multiplied by
$10^{16}$ and rounded down. If their integer sum is $N$, the
quantity to be rounded up in \eqref{ceiling} belongs to
$[N/1000,(N+10)/1000)$. Each interval determines a unique
ceiling, $10632905252977$ and $10632538945493$, respectively.
The program retains exact fractions until the final ceiling.
The intermediate floors make the calculation easier to check by
hand. The command \texttt{python -B -S examples.py} reconstructs
the two columns from the rational trace in \code{results/examples.json}.
It also checks the C leaf with the largest individual entry,
on line 38 of the CSV file. Add \verb|--reprice| and omit
\code{-S} to recompute the traces from the grids.

\newpage
\subsection{Scope of the two verification runs}
Use a fresh 64-bit environment with assertions enabled. The
reference configuration uses CPython 3.12.7, NumPy 1.26.4,
SciPy 1.13.1, Numba 0.60.0, llvmlite 0.43.0 and
threadpoolctl 3.5.0. From the extracted directory run
\begin{verbatim}
python -m pip install -r requirements.txt
python -B verify.py
python -B verify.py --alternative --jobs 3
\end{verbatim}
The first verification checks the fixed data, all potential pairs,
the opening, the 135 planes, the physical rectangles, the 21,555
individual entries and the polynomial bounds. The alternative
uses the same analytic reduction and the same proposed certificate.
It changes several parts of the computation.

\begin{itemize}
\item The second opening calculation uses trial overlaps on a
$2^{-52}$ grid and a recursive upper hull. It checks 31,329
mean pairs and 908,777 first-axis supports. To find the hull,
split a chord at a point of largest positive excess above it.
A parallel line through that point supports the subproblem,
so the point belongs to its upper hull. Continue until all
chords dominate their intermediate points.
\item The second plane calculation treats the entire square.
To verify the fifteen aggregate triples after changing weights,
it uses a separate binary code for the remaining entropy and
tests the resulting affine expression at both endpoints of
the common-zero probability interval $[0,1]$.
\item The interval test \eqref{interval} checks all 3,799,305
state pairs with arbitrary-precision integers. A separate check
expands the scalar maximum directly into 18 lines on 216 cases.
Direct rational interpolation checks the one-state bounds at
1,783,323 grid points over the 27 tables.
\item Further tests cover 65,536 dyadic lengths, 903 code slopes,
71,189 clipped entries and 396,294 cap inequalities. At 14,266,584
grid points for each of the two arrays, a separate calculation
reuses the trial multipliers. It checks equality for the posterior
additions and domination for the history prices. The latter
calculation may choose a cheaper valid code at a neighboring
reference probability.
\item The second physical calculation shares the one-state and
replacement arrays, opening table, elementary bounds and slope
data with the first. It recomputes the intercepts, derives the
affine correction from the gradient and evaluates the interpolated
square. It then uses \eqref{bern} to recover every coefficient
and checks the closed vertical strips.
\end{itemize}

Floating-point computations supply trial prices, code probabilities,
multipliers and square roots. The programs check ranges and
feasibility before using them. The proof requires the directed
inequalities for the selected proposals. No guarantee on the
accuracy of an optimizer is needed. A different proposal can
change a ceiling. The supplied driver requires exact agreement
with the recorded integers.

\subsection{Checks starting at the coefficient matrices}
The command \verb|python -B -S verify.py --bounds| uses the
stored matrices. This shorter run checks the geometry, polynomial
step and strict base comparison. It omits the calculation of
the matrices. Maximizing in the reverse order and retaining
exact rational maxima in either order all give the same global
bound $\mathrm H$. Rounding at both steps in \eqref{axis}
adds less than two integer units, since the outer weights are
nonnegative and sum to one.

As another check, bisect both local axes twice. On a single
axis the coefficients $(a,b,c)$ on the first half are
$(a,(a+b)/2,(a+2b+c)/4)$, with the last one shared by the
second half. The two other coefficients there are $(b+c)/2,c$.
This follows by substitution. Each round on both axes multiplies
the common denominator by 16. Before subdivision, after one round
and after two rounds, the numbers of blocks with a coefficient
above $\mathrm H$ are 13, 1 and 0. The largest numerator among
the $2395\cdot16\cdot9=344{,}880$ final entries is
$2721929970046208=256\mathrm H$. Two further evaluations, by
interpolation and by the symmetric bilinear form of a quadratic
on each subinterval, agree at every position. These comparisons
all start from the same coefficient ceilings.

\section{Local gains and the interpolation threshold}\label{comparison}
\subsection{Independent templates at the E corner}
We keep the strategy of the E leaf in Table~\ref{leafexamples}
and change one estimate at its lower left corner. The means
there are $x=29/128$ and $y=7/16$. We can realize them at
one shared site. Give 128 rows distinct seven-bit labels and
16 columns distinct four-bit labels in disjoint blocks. Each word
has zeros on the other block. Set the shared bit to one in
29 rows and seven columns. The private labels ensure recovery
in the difference formulation.

In field ten, $f=4$ and $\tau=3/4$. The intersection can occur
only at the shared site. Thus an empty mark of probability
$\alpha=1-\tau j$ specifies a single ordinary state $s=(a,b)$.
By \eqref{mom},
\[
 a=(x-\tau j)/\alpha,\qquad b=(y-\tau j)/\alpha,\qquad
 (x-\tau j)(y-\tau j)=(1-\tau)j(1-\tau j).
\]
The last equation reduces to $3j^2/4-383j/512+203/2048=0$.
The polynomial decreases on $[0,x]$ and changes sign between
$0.15732106$ and $0.15732107$. On this interval $a,b$ decrease
with $j$ and satisfy \mbox{$0<a<b<1/2$}.

First use the certified posterior plane in \eqref{planes}.
For key 104 and collection E the coefficients are
\[
 A=82704953373135/2^{50},\qquad
 2^{23}(B,C,F)=(-315336,-181879,-666638).
\]
The maximum in \eqref{intercept} occurs at
$(121,15876)/32768$. With $P_{\Mark}=-w_{10}\ell_{\Mark}\cdot\bar m$
from row 529, evaluating the affine function at the two ends
of the bracket gives
\[
 T(j)=\alpha A+(x-\tau j)B+(y-\tau j)C
       +(1-\tau)j F+\tau jP_{\Mark}<0.050296 .
\]

Now use independent templates as in Section~\ref{transport}
and keep the projection tests. For the same posterior law the
corresponding terms of \eqref{lateformula}, before any
rounding of the states, are
\[
 T_0=w_{10}\alpha^2\Psi_0(s,s)
       +\alpha[U_{\rm rep}(a,b)-\theta_{10}M_4(a,b)/2].
\]
The square of $\alpha$ counts two independent empty marks. The
other terms involve just one draw. We lower-bound this new
\emph{estimate} to test whether it can certify the target at
this corner. Since $b+t<1$,
\begin{align*}
 2\Psi_0(s,s)={}&h(a)(1-b)(1-b-t)+h(b)(1-a)(1-a-t)\\
 &+(1-a)^2 F_Y(0)+(1-b)^2 F_X(0).
\end{align*}
The constant cut $U=V=b$ gives $L_Y,L'_Y\le b^2$ and hence
$F_Y(0)\ge2\lambda h(b)-b^2 h(a)$. Exchange $a,b$ for $F_X(0)$.
For the code slopes $(s_1,s_2)=(54025/8192,6331/4096)$ use
$p_1=1/100<a$ and $p_2=1/4<b$. Both code constants for each
direction in \eqref{urep} are at least $h(p_i)-s_i p_i$.
For an upper bound on $M_4$ use the increasing function
$F_4(z)=(1+3z)\log(1+3z)-3z\log(3z)$.

With 20 terms in \eqref{logseries}, bound positive entropy
terms at the lower endpoints for $a,b$ and subtracted ones at
the upper endpoints. This gives
\[
 \Psi_0(s,s)>0.679958,\qquad U_{\rm rep}>0.007995,\qquad
 M_4<0.673721,\qquad T_0>0.050756 .
\]
Thus the change exceeds $0.00046$ before normalization.
At the corner the basis selects $U_D[0,0]$. Replacing the
separately maximizing overlaps in this entry by the true ones
of the example costs at most
\[
 \frac{15}{64}\sum_{k=10}^{18}|\eta_{c,k}+\widetilde b_k|
 <6\cdot10^{-8},
\]
using the nine corner prices in \eqref{box} and the width
of the common overlap interval. Allowing one unit for the
ceiling, the new normalized estimate is therefore greater than
\[
 \frac{10631334014677-1}{10^{13}}
   +\frac{0.00046-0.00000006}{\normc}>1.06359 .
\]
This comparison fixes every other estimate, including the
history planes. It gives no lower bound on the sum rate or on
the performance of a different choice of parameters.
To verify the inequalities and recompute the intercept, run
\begin{verbatim}
python -B examples.py --reprice
\end{verbatim}

\subsection{Evaluating two potential vectors}
A second example measures the full saving in \eqref{save}
relative to the entropy bounds on both prices. In field ten use
the ordinary state $(a,b)=(37/300,37/90)$ with mass
$\alpha_0=9000/10369$ and put the remaining mass on $\Mark$.
Use disjoint private labels as above with 10369 words per family.
At the shared site give 2479 rows and 5069 columns a one.
Start with independent bits of means $a,b$, multiply the $11$
mass by four and multiply all four entries by
$\alpha_0=1/(1+3ab)$. This gives the required means
$(x,y)=(2479,5069)/10369$. Given the two bits, draw uniform
labels independently in the two classes they specify. This
scaled law is the field-ten law by Lemma~\ref{gibbs}.
Marking the shared site produces the stated distribution.

Index the two vectors in collection C by their row numbers
79 and 529. By
\eqref{pair} and independence the expected saving is at least
\[
 \big[\alpha_0\ell_{79}+(1-\alpha_0)\ell_{529}\big]\cdot\bar m
 =\frac{2159339577152611}{57722299410808832}>0.0374 .
\]
Multiplying by $w_{10}$ gives more than $0.00346$ bits at this
site. To evaluate the weighted mean and the equivalent average
over four ordered pairs, run
\begin{verbatim}
python -B -S state_example.py
\end{verbatim}

\subsection{Why the coarse grid contains the threshold}
The restriction on the interval in \eqref{coarseexact}
is necessary for a bound valid for all ordinary states.
Use field ten and put $a=1/2$, $a'=0$, $b'=3/4$ and $b=z$ with
$3/4\le z\le1$. Here $M_X=0$, so all three $X$ deductions
vanish and $B_X=\lambda$. We claim that
\[
 S(z)=\lambda(1-z)/16+(1-z-t)_+/32 .
\]
This example concerns the local optimization over cuts.

To see the claim, fix a $Y$ cut and put $W=U+V-1$,
$\mu=\E W=z-1/4\ge1/2$, $D=\E(-W)_+$ and $\xi=(1-z-t)_+$.
The identity $k_0(U,V)=(1-U)(1-V)-(-W)_+$ gives
\[
 K_Y=(1-z)/4-D,\qquad L_Y\ge \xi/4-D .
\]
For the second estimate, first fix $U$. Both arguments of the
minimum in \eqref{cutdefs} are at least
$(1-U)\xi-\E_V(-W)_+$. The constant cut $U=3/4,V=z$
has $D=0$ and attains both bounds. Any gain over this cut in
$g_Y-\lambda K_Y$ is at most
\[
 (\lambda+1/2)D-\frac{2\lambda}{\ln2}(\Var U+\Var V)
\]
by the entropy curvature bound in Lemma~\ref{scalarbound}.
Since $(-W)_+\le(W-\mu)^2/(4\mu)$ and the predictions are
independent, $D\le(\Var U+\Var V)/(4\mu)$. Hence the gain is
nonpositive, using $\lambda>1/3$. We obtain
$B_Y=\lambda H_Y-\lambda(1-z)/4-\xi/8$.
Substituting $C_X=1/2$ and $C_Y=(1-z)/4$ into
\eqref{save} proves the claim.

At $z_*=1-t$, let $T$ take $z_*\pm1/100$ with equal
probabilities. Both endpoints belong to $[3/4,1]$. Then
$\E S(T)-S(z_*)=1/6400$, whereas the right side of
\eqref{coarseexact} vanishes because $M_X=0$.
The coarse grid splits the interval at $z_*$.
The fine grid may cross it and uses \eqref{fineexact}.


\begin{thebibliography}{9}
\bibitem{LVLE}
I.~Levi, D.~Vilenchik, M.~Langberg, and M.~Effros, ``Zero vs.\
$\epsilon$ error in interference channels,'' in \emph{Proc. IEEE
Inf. Theory Workshop}, 2013, pp.~1--5,
doi: \href{https://doi.org/10.1109/ITW.2013.6691281}{10.1109/ITW.2013.6691281}.
See also \href{https://arxiv.org/abs/1307.6779v2}{arXiv:1307.6779v2}.
\bibitem{NY}
C.~Nair and M.~Yazdanpanah, ``On the AND-OR interference channel
and the sandglass conjecture,'' in \emph{Proc. IEEE Int. Symp.
Inf. Theory}, 2020, pp.~1540--1545,
doi: \href{https://doi.org/10.1109/ISIT44484.2020.9174073}{10.1109/ISIT44484.2020.9174073}.
\bibitem{AS}
R.~Ahlswede and G.~Simonyi, ``On the optimal structure of recovering
set pairs in lattices: The sandglass conjecture,'' \emph{Discrete
Math.}, vol.~128, nos.~1--3, pp.~389--394, 1994,
doi: \href{https://doi.org/10.1016/0012-365X(94)90129-5}{10.1016/0012-365X(94)90129-5}.
\bibitem{MSV}
A.~Mond, V.~Souza, and L.~Versteegen, ``The sandglass conjecture
beyond cancellative pairs,'' 2025,
\href{https://arxiv.org/abs/2508.21819v1}{arXiv:2508.21819v1}.
\bibitem{Costa}
S.~Costa, ``An improved upper bound for recovering pairs,'' 2026,
\href{https://arxiv.org/abs/2610.03851v1}{arXiv:2610.03851v1}.
\bibitem{D1}
D.~Demin, ``Recovering pairs by opposite orders of exposure,''
Zenodo preprint, Dec.~12, 2026,
doi: \href{https://doi.org/10.5281/zenodo.25134709}{10.5281/\allowbreak{}\mbox{zenodo.25134709}}.
\bibitem{D2}
D.~Demin, ``Recovering pairs and a finite maximum,'' Zenodo preprint,
Dec.~13, 2026,
doi: \href{https://doi.org/10.5281/zenodo.25143793}{10.5281/zenodo.25143793}.
\bibitem{FH}
Y.~Fang and H.~Huang, ``On cancellative pairs of families of
subsets,'' 2026, \href{https://arxiv.org/abs/2609.01483v2}{arXiv:2609.01483v2}.
\bibitem{BG}
S.~Beigi and A.~Gohari, ``Monotone measures for non-local
correlations,'' \emph{IEEE Trans. Inf. Theory}, vol.~61, no.~9,
pp.~5185--5208, Sep.~2015,
doi: \href{https://doi.org/10.1109/TIT.2015.2452253}{10.1109/TIT.2015.2452253}.
See also \href{https://arxiv.org/abs/1409.3665v4}{arXiv:1409.3665v4}.
\end{thebibliography}
\end{document}